\documentclass[11pt,a4paper]{article}
\usepackage[T1]{fontenc}
\usepackage{lmodern}
\usepackage{amsmath,amssymb}
\usepackage{graphicx}
\usepackage[margin=28mm]{geometry}
\usepackage{microtype}

\usepackage{braket}
\usepackage{xcolor}
\usepackage{verbatim}
\usepackage{tikz}
\usepackage{enumitem}
\usetikzlibrary{arrows.meta,positioning,calc,fit,backgrounds}

\definecolor{nqsblue}{HTML}{005580}   
\definecolor{nqslight}{HTML}{80D4F5}  
\definecolor{nqsgray}{HTML}{969696}   
\definecolor{nqspale}{HTML}{E3E3E3}   
\definecolor{nqsink}{HTML}{202020}   

\colorlet{nqsteal}{nqsblue}

\definecolor{nqscurve}{HTML}{4263FF}

\colorlet{tealline}{nqsblue}
\colorlet{ochre}{nqslight}
\colorlet{ochreline}{nqsgray}

\tikzset{nqsnode/.style={circle,draw=nqsblue!85!black,line width=.85pt,fill=nqslight,minimum size=6.5mm,inner sep=0pt},
 nqsbox/.style={draw=nqsgray!90!black,line width=.85pt,fill=nqspale,rounded corners=2pt,minimum height=8mm,align=center},
 nqsarr/.style={-{Latex[length=2mm]},line width=.85pt,draw=nqsgray!85!black}}

\tikzset{
  nqs/.style={
    font=\small\sffamily,
    text=nqsink,
    line cap=round,
    line join=round
  },
  nqs/box/.style={
    draw=nqsblue,
    fill=nqslight,
    rounded corners=3pt,
    line width=.8pt,
    minimum height=9mm,
    inner sep=5pt,
    align=center
  },
  nqs/smallbox/.style={
    nqs/box,
    minimum height=7mm,
    inner sep=3pt
  },
  nqs/unit/.style={
    circle,
    draw=nqsblue,
    fill=nqslight,
    line width=.8pt,
    minimum size=6.5mm,
    inner sep=1pt
  },
  nqs/hidden/.style={
    nqs/unit,
    fill=nqsblue!18
  },
  nqs/edge/.style={
    draw=nqsgray!55,
    line width=.55pt
  },
  nqs/arrow/.style={
    -{Stealth[length=2.2mm]},
    draw=nqsblue,
    line width=.9pt
  },
  nqs/note/.style={
    font=\footnotesize\sffamily,
    text=nqsgray,
    align=center
  },
  nqs/panel/.style={
    font=\small\sffamily\bfseries,
    anchor=west
  }
}

\tikzset{
  nqs/box/.append style={
    draw=nqsblue,
    fill=nqslight!25!white
  },
  nqs/unit/.append style={
    draw=nqsblue,
    fill=nqslight
  },
  nqs/hidden/.append style={
    draw=nqsgray,
    fill=nqspale
  },
  nqs/edge/.append style={
    draw=nqsgray
  },
  nqs/arrow/.append style={
    draw=nqsblue
  },
  nqs/note/.append style={
    text=black!65
  },
  nqsnode/.append style={
    draw=nqsblue,
    fill=nqslight
  },
  nqsbox/.append style={
    draw=nqsgray,
    fill=nqspale
  },
  nqsarr/.append style={
    draw=nqsgray
  }
}

\title{Neural Quantum States for Strongly Correlated Systems}
\author{
  Annabelle Bohrdt\\[0.4em]
  \small Ludwig-Maximilians-Universit\"at M\"unchen\\
  \small Faculty of Physics and Arnold Sommerfeld Center
  for Theoretical Physics
}
\date{Lecture notes for the MLCQS (FOR5919) Erlangen winter school, December 2026, based on the lecture notes for the J\"ulich autumn school 2026}

\begin{document}

\maketitle

\begin{abstract}
These lecture notes provide an introduction to neural quantum states, in particular as variational representations of strongly correlated quantum systems. We develop intuition for their ability to represent quantum many-body states and discuss common neural-network architectures. We explain the basic principles of training neural quantum states and provide a brief overview of optimization methods. We also motivate fermionic constructions based on determinants and pairing wavefunctions. The emphasis is on physical intuition, illustrative examples, and the interplay between expressivity, sampling, and optimization. These notes are intended as an introduction for newcomers to the field rather than an exhaustive review of the literature.
\end{abstract}

\tableofcontents
\clearpage

\section{Introduction}
Numerically simulating strongly correlated quantum systems is in general a challenging task: 
as the Hilbert space dimension grows exponentially, an exact representation is no longer feasible. Analytical approximations are often based on weak interactions or correlations and cannot be applied in the strongly correlated regime. 
In one dimension, matrix product states (MPS) constitute the state of the art to represent quantum many-body states efficiently, i.e. with a number of parameters that scales polynomially with the system size; see Ref.~\cite{Schollwoeck2011} for a review. 
Tensor network states in general make use of locality in order to efficiently represent states. For MPS and their one-dimensional structure, which renders the optimization through the density matrix renormalization group algorithm highly efficient, this however poses  limitations on the class of states that can be represented with a number of parameters that scales polynomially and not exponentially with the system size. In particular the simulation of two-dimensional systems becomes highly challenging for MPS. 
A conceptually different approach has been taken in variational Monte Carlo:
Before the advent of neural quantum states, variational Monte Carlo was commonly based on physically motivated trial wavefunctions. Typical examples include Slater--Jastrow states in continuum electronic-structure calculations and Gutzwiller-projected Fermi-sea
or BCS states for lattice models \cite{Becca_Sorella_2017}. In these approaches, the qualitative structure of the wavefunction is chosen from physical intuition, while a comparatively small or structured set of variational parameters is optimized stochastically. 

In 2017, a seminal paper proposed a new class of variational states: neural quantum states \cite{Carleo2017}. 
The basic idea is that a neural network is used to approximate the quantum many-body state:
\begin{equation}
    \ket{\psi_\theta} = \sum_{\mathbf{s}}\psi_\theta(\mathbf{s})\ket{\mathbf{s}},
\end{equation}
where the network parameters $\theta$\footnote{typically the weights and biases, see below for more details.} are the variational parameters of the ansatz. 
The sum runs over all possible configurations spanning a basis of the Hilbert space, e.g. for a spin-$1/2$ system all possible spin configurations in the z-basis, or for itinerant systems like a Fermi-Hubbard model all Fock space configurations. 
The input to the network is then a given basis configuration $\mathbf{s}$, and the output is the corresponding wavefunction coefficient $\psi_\theta(\mathbf{s})$. 
The same construction can be employed also in first quantization, where the input is the position of all $N$ particles $\{\mathbf{r}_i\}_{i=1,...,N}$. 
We will in the following restrict ourselves to pure states, but note that density matrices can also be represented by neural quantum states with results for finite temperature states as well as open system dynamics. 
Neural quantum states generalize the philosophy of more conventional variational Monte Carlo approaches by replacing part or all of the hand-designed correlation structure by a highly flexible parametrization with many trainable parameters, thus to some degree trading interpretability against expressivity of the ansatz. We will discuss in more detail below in Sec.~\ref{sec:Exact} how physically motivated design choices can be combined with neural networks.

Contrary to typical machine learning problems, in general there exists no training data in this approach. The neural network represents the quantum state of interest, and therefore encodes the probability distribution from which one obtains samples according to the state following the Born rule. These samples are distributed as projective measurement outcomes of the current state in
the chosen reference or computational basis. 
The data, i.e. the samples, is thus generated by the network itself, and each training step corresponds to a newly generated dataset. The updates to the network parameters are calculated based on these samples, and ideally, upon updating the network parameters many times, the quantum state represented by the neural network is very close to the desired state, e.g. the ground state of a given Hamiltonian. This optimization procedure, discussed in more detail in Sec.~\ref{sec:Training}, follows the standard variational Monte Carlo approach: sample from the state, estimate expectation values from those samples, and update the variational parameters accordingly. 

\begin{figure}[t!]
 \centering
 \includegraphics[width=0.8\textwidth]{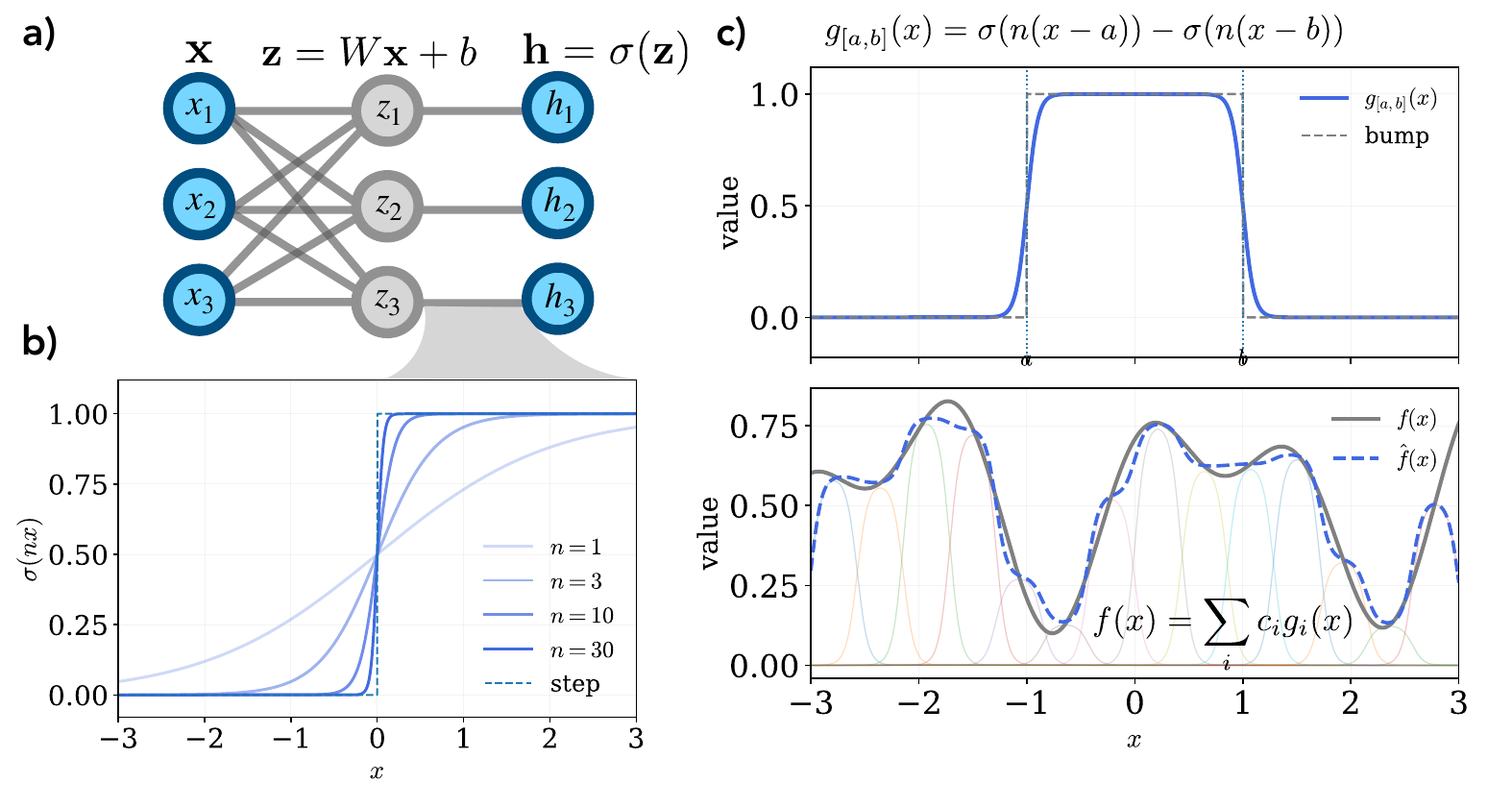}
 \caption{a) Basic building blocks of a feed-forward neural network. The input vector
$\mathbf{x}$ is transformed by an affine map $\mathbf{z}=W\mathbf{x}+\mathbf{b}$,
followed by a non-linear activation $\mathbf{h}=\sigma(\mathbf{z})$, depicted in b). c)
a sigmoid activation can be combined to form approximate window functions, which in
turn can be summed to approximate a target function.}
 \label{Fig:non-linearity}
\end{figure}

Compared to tensor networks, locality is not automatically built into a generic neural network architecture. It can, however, be incorporated through architectural choices such as local connectivity, convolutional layers, or equivariant constructions. 
Given the great expressivity of neural networks (to be discussed more below), the hope behind neural quantum states is to be able to represent a large class of interesting quantum many-body states efficiently. 

\index{Non-linearity}
Neural networks most generally consist of linear parts, i.e. matrix multiplications, and non-linear activation functions, see Fig.~\ref{Fig:non-linearity}. 
These non-linear activation functions essentially give the neural network their power. Neural networks with already one hidden layer are universal function approximators: they can represent any continuous function on a bounded domain to arbitrary accuracy, given enough neurons \cite{Cybenko1989,Hornik1989,Leshno1993}. 
More formally, let $K \subset \mathbb{R}^n$ be compact and let $f \in C(K)$.
Let $\sigma : \mathbb{R} \to \mathbb{R}$ be a non-polynomial, continuous activation function. 
Then for every $\varepsilon > 0$, there exists an integer $N \in \mathbb{N}$ and parameters 
$a_i \in \mathbb{R}$, $w_i \in \mathbb{R}^n$, $b_i \in \mathbb{R}$ such that the function
\begin{equation}
    \hat f(x) = \sum_{i=1}^N a_i \,\sigma(w_i \cdot x + b_i)
\end{equation}
satisfies
\begin{equation}
\sup_{x \in K} \lvert f(x) - \hat f(x) \rvert < \varepsilon.    
\end{equation}
The basic intuition behind this theorem is as follows: a small network with a non-linear activation like a sigmoid, defined as 
\begin{equation}
    \sigma (x) = 1/(1+e^{-x}),
\end{equation}
can approximate a 'bump'. Consider an interval $[a,b]$, then the function
\begin{equation}
    g(x) = \sigma(n(x-a)) - \sigma(n(x-b)) 
\end{equation}
approximates a function that is $1$ on the interval $[a,b]$ and 0 else in the limit of large $n$, see Fig.~\ref{Fig:non-linearity}c). Any function $f$ that is piece-wise constant can now be approximated by sums of such small neural networks. 
A neural network essentially is a finite sum of functions of the form $c \sigma (a x + b)$, and the number of neurons determines how many such functions we sum over. In the case of neural quantum states, the neural network often maps from discrete numbers, like $\pm1$ on each site for a spin-1/2 system, to a  wavefunction coefficient. Restricted Boltzmann machines have been shown to approximate probability distributions over discrete variables arbitrarily well \cite{LeRoux2008}.  
Note that in practice, there are two potential problems with this theorem: (i) it does not guarantee an \emph{efficient} representation, such that potentially prohibitively many parameters are needed; and (ii) it only makes a statement about expressivity, not about trainability: finding the set of parameters that corresponds for example to a desired many-body state is not guaranteed.

The main promise, and at the same time the main mystery, of neural quantum states is their expressivity: per the universal function approximator theorem, neural networks can in principle represent any smooth function with arbitrary accuracy. In practice, we are however limited to a finite number of variational (read: network) parameters. This poses the question: how expressive is a neural network with a fixed number of parameters? A closely related question pertains to how the network makes use of these parameters to represent a desired quantum state, and how we should choose the network architecture for a given problem. 
While the original work in Ref.~\cite{Carleo2017} focused on restricted Boltzmann machines, many different network architectures are now being used as neural quantum states, ranging from convolutional neural networks to Transformers. We will discuss common architectures in Sec.~\ref{sec:arch}. Additionally, standard neural network architectures can be combined with physically motivated constructions, such as determinants. Specific choices for fermionic systems will be introduced in Sec.~\ref{sec:fermions}.
Depending on the problem under consideration, different representations can be chosen, e.g. regarding the reference basis, reference sign structure, complex versus real output, or representation of a density matrix for mixed states. Many of these design choices are subject of ongoing research. We will discuss some aspects of these choices in Sec.~\ref{sec:TrainAndDesign}. 

Early work has shown that some interesting quantum many-body states can be represented exactly by a neural network, sometimes by default, sometimes per clever choice of the network architecture. We will start these lecture notes by discussing some of these instances in section \ref{sec:Exact} to gain a feeling for how the specific architecture and/or non-linearities can be used to enforce physical properties of the state under consideration. 
Through physically inspired architectures, we can gain not only an advantage in expressivity for the problem under consideration, but also some sense of interpretability. However, the guiding principle for what neural quantum states can represent efficiently remains a subject of ongoing research. This is to be contrasted with one of the state-of-the-art methods to numerically capture quantum many-body systems, namely matrix product states (MPS). In the case of MPS, the entanglement constitutes a guiding principle, which limits which states can be efficiently represented. 
Entanglement properties of neural quantum states depend, once again, on architectural choices, such as number and choice of non-linearities, but at least some volume law entangled states can be represented efficiently using neural quantum states \cite{Deng2017,Denis2025}. We will discuss the relation between matrix product states and neural quantum states as well as the latter's entanglement properties in more detail in section \ref{sec:Entanglement}

The focus of these notes is on variational pure-state NQS for strongly correlated lattice systems, with short comments on continuum fermions and time evolution. Other important directions, such as density-matrix parametrizations, open-system dynamics, and neural representations of operators, are mentioned only briefly.
These lecture notes are intended as an introduction and rough overview, not as a comprehensive and exhaustive review. For the latter, see e.g. Refs.~\cite{Medvidovic2024} and \cite{Lange2024_review} for general reviews and \cite{Schmitt2025} for a review on time evolution methods with neural quantum states.

\subsection{Exactly representable states}\label{sec:Exact}

\begin{figure}[tbp]
\centering
\resizebox{0.98\linewidth}{!}{%
\begin{tikzpicture}[nqs,x=1cm,y=1cm]

  \node[nqs/panel] at (0,3.3) {(a) RBM};

  \foreach \i in {1,...,4}{
    \node[nqs/unit] (v\i)
      at ({.3+(\i-1)*1.05},.6) {$s_{\i}$};
    \node[nqs/hidden] (h\i)
      at ({.3+(\i-1)*1.05},2.3) {$h_{\i}$};
  }

  \begin{scope}[on background layer]
    \foreach \i in {1,...,4}{
      \foreach \j in {1,...,4}{
        \draw[nqs/edge] (v\i)--(h\j);
      }
    }
  \end{scope}

  \node[nqs/note] at (1.9,-.1)
    {Visible configurations};

  \node[nqs/panel] at (4.8,3.3) {(b) GHZ constraints};

  \foreach \i in {1,...,4}{
    \node[nqs/unit] (g\i)
      at ({5+(\i-1)*1.05},.6) {$s_{\i}$};
  }

  \foreach \i/\j in {1/2,2/3,3/4}{
    \node[nqs/hidden] (c\i)
      at ({5.525+(\i-1)*1.05},2.3) {$h_{\i}$};

    \draw[nqs/edge] (c\i)--(g\i);
    \draw[nqs/edge] (c\i)--(g\j);
  }

  \node[nqs/note] at (6.6,-.1)
    {$s_i=s_{i+1}$};

  \node[nqs/panel] at (9.5,3.3)
    {(c) Toric-code stars};

  \draw[nqsgray!60] (9.6,1.1)--(13.6,1.1);
  \draw[nqsgray!60] (10.6,-.3)--(10.6,2.5);
  \draw[nqsgray!60] (12.6,-.3)--(12.6,2.5);

  \node[nqs/hidden] at (10.6,1.1) {$h_1$};
  \node[nqs/hidden] at (12.6,1.1) {$h_2$};

  \foreach \x/\y/\lab in {
    9.6/1.1/1,
    10.6/2.2/2,
    10.6/0/3,
    11.6/1.1/4,
    12.6/2.2/5,
    12.6/0/6,
    13.6/1.1/7
  }{
    \node[nqs/unit,minimum size=5.5mm]
      at (\x,\y) {$s_{\lab}$};
  }

  \node[nqs/note] at (11.6,-.75)
    {$\displaystyle\prod_{e\in +_v}s_e=1$};

\end{tikzpicture}%
}
\caption{
Hidden variables mediate correlations and impose constraints.
(a) A restricted Boltzmann machine.
(b) The GHZ construction uses one hidden unit for each neighboring
equality constraint.
(c) Two adjacent toric-code stars, with hidden units at vertices
and visible spins on seven distinct links.
The shared link belongs to both stars.
}
\label{fig:RBM_exact}
\end{figure}
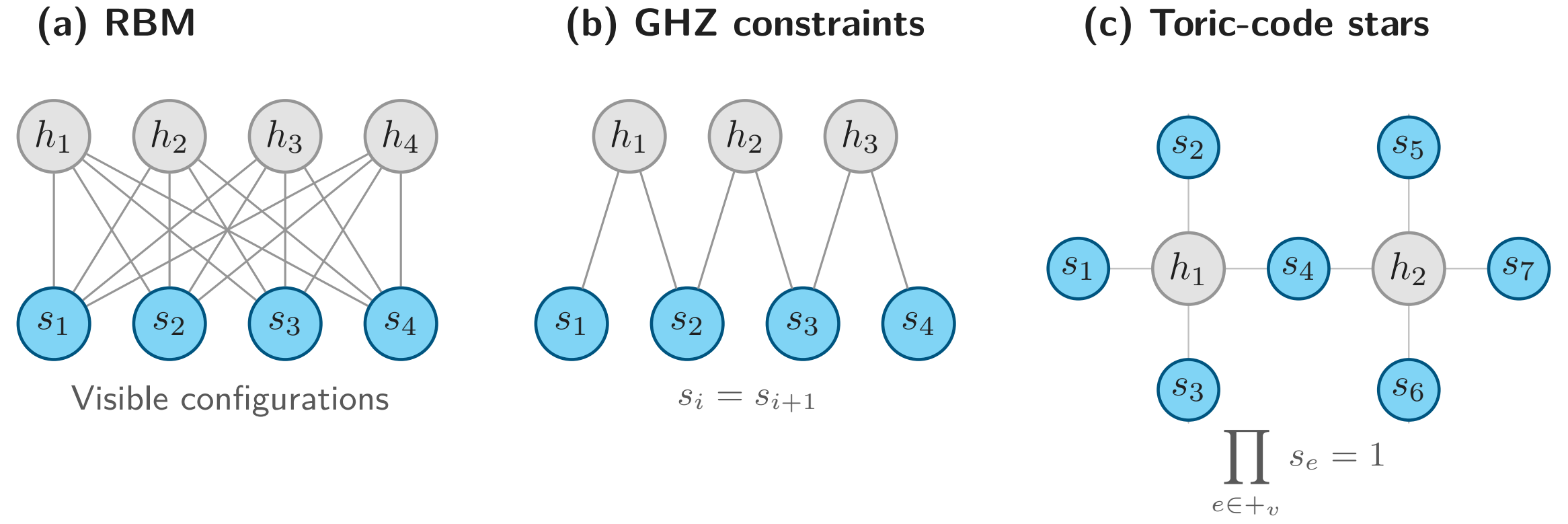


\index{Restricted Boltzmann machines}
Historically, restricted Boltzmann machines (RBMs), see Fig.~\ref{fig:RBM_exact}a) have been used as the first neural quantum states \cite{Carleo2017}. While other architectures may exhibit more expressivity, RBMs often enable a better understanding.
We can write an RBM wavefunction for spins $s_i=\pm 1$ with $M$ hidden units as
\begin{equation}
    \psi_{\mathrm{RBM}}(\mathbf{s})
    =
    \exp\left(\sum_i a_i s_i\right)
    \prod_{\mu=1}^{M}
    2\cosh\left(
        b_\mu + \sum_i W_{i\mu}s_i
    \right).
\end{equation}

In the following, we want to use this RBM representation to demonstrate how different types of quantum states can be represented. We start by the $N$-spin GHZ state, which constitutes a a simple explicit example of the exact RBM representation of stabilizer states \cite{Pei2021,Zhang2025},
\begin{equation}
    |\mathrm{GHZ}\rangle
    =
    \frac{1}{\sqrt{2}}
    \left(
        |\uparrow\uparrow\cdots\uparrow\rangle
        +
        |\downarrow\downarrow\cdots\downarrow\rangle
    \right),
\end{equation}
whose computational-basis amplitudes are nonzero only if
$s_1=s_2=\cdots=s_N$.
This global condition can be enforced by nearest-neighbor equality constraints,
\begin{equation}
    \psi_{\mathrm{GHZ}}(\mathbf{s})
    \propto
    \prod_{i=1}^{N-1}
    \delta_{s_i,s_{i+1}} .
\end{equation}
Each equality constraint can be implemented by one complex hidden unit\footnote{For real finite RBM parameters, these hard zeros cannot be enforced exactly; see the discussion below.}, see Fig.~\ref{fig:RBM_exact}b):
\begin{equation}
    2\cosh\left[
        \frac{i\pi}{4}(s_i-s_{i+1})
    \right]
    =
    \begin{cases}
        2, & s_i=s_{i+1},\\
        0, & s_i\neq s_{i+1}.
    \end{cases}
\end{equation}
Thus, choose $M=N-1$ hidden units, no visible or hidden biases, $a_i=0$, $b_\mu=0$,
and weights
\begin{equation}
    W_{i\mu}
    =
    \frac{i\pi}{4}\delta_{i,\mu}
    -
    \frac{i\pi}{4}\delta_{i,\mu+1},
    \qquad
    \mu=1,\dots,N-1 .
\end{equation}
The resulting RBM wavefunction is
\begin{equation}
    \psi_{\mathrm{RBM}}(\mathbf{s})
    =
    \prod_{\mu=1}^{N-1}
    2\cosh\left[
        \frac{i\pi}{4}(s_\mu-s_{\mu+1})
    \right].
\end{equation}
Therefore,
\begin{equation}
    \psi_{\mathrm{RBM}}(\mathbf{s})
    =
    \begin{cases}
        2^{N-1}, & s_1=s_2=\cdots=s_N,\\
        0, & \text{otherwise}.
    \end{cases}
\end{equation}
After normalization, this gives exactly
\begin{equation}
    |\psi_{\mathrm{RBM}}\rangle
    =
    \frac{1}{\sqrt{2}}
    \left(
        |\uparrow\uparrow\cdots\uparrow\rangle
        +
        |\downarrow\downarrow\cdots\downarrow\rangle
    \right).
\end{equation}

This example demonstrates how hidden units can be used to enforce local constraints, in this case $s_i=s_{i+1}$. 

Similarly, hidden units can be used to enforce local parity constraints, see also \cite{Deng2017a}. 
Our next example is the toric-code Hamiltonian \cite{Kitaev2003} on a square lattice with periodic boundary conditions, with spins on links (edges) of a square lattice, indexed by \(e\):
\begin{equation}
    H_{\mathrm{TC}}
    =
    -\sum_v A_v
    -
    \sum_p B_p ,
    \qquad
    A_v=\prod_{e\in +_v}\sigma^x_e,
    \qquad
    B_p=\prod_{e\in \partial p}\sigma^z_e .
\end{equation}
We work in the $\sigma^x$-basis,
\begin{equation}
    \sigma^x_e |s_e\rangle_x = s_e |s_e\rangle_x,
    \qquad
    s_e=\pm 1 .
\end{equation}
In this basis, the vertex constraint $A_v=1$ becomes
\begin{equation}
    \prod_{e\in +_v}s_e = 1 .
\end{equation}
Thus a toric-code ground state may be written as an equal-weight superposition over closed-loop configurations,
\begin{equation}
    |\psi_{\mathrm{TC}}\rangle
    =
    \frac{1}{\sqrt{\mathcal N}}
    \sum_{\mathbf{s}:\,\prod_{e\in +_v}s_e=1\ \forall v}
    |\mathbf{s}\rangle_x .
\end{equation}

For this construction, we use hidden variables \(h_v\in\{0,1\}\) instead of the \(\{-1,+1\}\) convention used above. Summing over one such variable gives
\(\sum_{h=0,1}e^{hz}=1+e^z\).
The identity
\begin{equation}
  1+e^z=2e^{z/2}\cosh(z/2)
\end{equation}
relates the two conventions: the additional exponential can be absorbed into an overall normalization and shifts of the visible biases. With
\begin{equation}
    \psi_{\mathrm{RBM}}(\mathbf{s})
    =
    \prod_v
    \left[
        1+
        \exp\left(
            b_v+\sum_e W_{ev}s_e
        \right)
    \right],
\end{equation}
and one hidden unit per vertex, i.e. connecting to four visible units, enforces the local parity constraint. Choose
\begin{equation}
    b_v=\frac{i\pi d_v}{2},
    \qquad
    W_{ev}
    =
    \begin{cases}
        -\frac{i\pi}{2}, & e\in +_v,\\
        0, & \text{otherwise},
    \end{cases}
\end{equation}
where $d_v$ is the degree of vertex $v$. Then
\begin{equation}
    1+\exp\left(
        b_v+\sum_e W_{ev}s_e
    \right)
    =
    1+\prod_{e\in +_v}s_e .
\end{equation}
Therefore
\begin{equation}
    \psi_{\mathrm{RBM}}(\mathbf{s})
    =
    \prod_v
    \left(
        1+\prod_{e\in +_v}s_e
    \right)
    =
    \begin{cases}
        2^{N_v}, &
        \prod_{e\in +_v}s_e=1\quad \forall v,\\
        0, & \text{otherwise}.
    \end{cases}
\end{equation}
After normalization, this gives a toric-code ground state in the \(\sigma^x\) basis. The plaquette operators \(B_p\) flip the spins around plaquettes, and the equal-weight superposition is invariant under these flips. On a torus, the vertex constraints allow four winding-parity sectors. The sum displayed here includes all of them and chooses a particular equal-weight superposition of the sector states. A state restricted to one sector, or with independently chosen sector amplitudes, requires additional global information.

Apart from constraints, hidden units can also be viewed as effectively mediating correlations between visible units. 
Consider a spin Jastrow wavefunction
\begin{equation}
    \psi_{\mathrm{J}}(\mathbf{s})
    =
    \exp\left(
        \sum_i a_i s_i
        +
        \sum_{i<j} J_{ij}s_i s_j
    \right),
    \qquad s_i=\pm 1 .
\end{equation}
For real pair couplings \(J_{ij}\), this spin Jastrow state has an exact RBM representation with one hidden unit per nonzero pair coupling \cite{Pei2021}. The visible biases \(a_i\) may be retained unchanged.

For a single pair $(i,j)$, introduce a hidden unit coupled only to $s_i$ and $s_j$,
\begin{equation}
    \psi_{ij}(s_i,s_j)
    =
    2\cosh\left[
        w_{ij}\left(s_i+\eta_{ij}s_j\right)
    \right],
\end{equation}
where
\begin{equation}
    \eta_{ij}=\mathrm{sgn}(J_{ij}),
    \qquad
    w_{ij}
    =
    \frac{1}{2}
    \operatorname{arcosh}\left(e^{2|J_{ij}|}\right).
\end{equation}
If $s_i s_j = \eta_{ij}$, then
\begin{equation}
    \psi_{ij}(s_i,s_j)
    =
    2\cosh(2w_{ij})
    =
    2e^{2|J_{ij}|},
\end{equation}
whereas if $s_i s_j=-\eta_{ij}$, then
\begin{equation}
    \psi_{ij}(s_i,s_j)
    =
    2 .
\end{equation}
Thus,
\begin{equation}
    \psi_{ij}(s_i,s_j)
    =
    C_{ij}
    \exp\left(J_{ij}s_i s_j\right),
\end{equation}
with the spin-independent constant $C_{ij}=2e^{|J_{ij}|}$. Constants of this form only affect the overall normalization. Therefore, choosing one hidden unit for every pair $(i,j)$ gives
\begin{equation}
    \psi_{\mathrm{RBM}}(\mathbf{s})
    =
    \exp\left(\sum_i a_i s_i\right)
    \prod_{i<j}
    2\cosh\left[
        w_{ij}
        \left(
            s_i+\mathrm{sgn}(J_{ij})s_j
        \right)
    \right].
\end{equation}
Using the identity above,
\begin{equation}
    \psi_{\mathrm{RBM}}(\mathbf{s})
    \propto
    \exp\left(
        \sum_i a_i s_i
        +
        \sum_{i<j}J_{ij}s_i s_j
    \right)
    =
    \psi_{\mathrm{J}}(\mathbf{s}) .
\end{equation}
Hence a spin Jastrow state is exactly representable by an RBM with one hidden unit per nonzero pair interaction.

These examples demonstrate how hidden units can encode correlations as well as enforce constraints between the visible units. 
Along the same lines of reasoning, it has been shown that an exact representation of a variety of states is efficiently possible using neural quantum states, e.g. the Laughlin state \cite{Clark2018,Kaubruegger2018,Glasser2018} or Toric code ground states with independently tunable topological-sector amplitudes \cite{Chen2025}. 
Using deeper networks and more advanced architectures, the same intuition applies in principle. 

The GHZ and toric-code hard-constraint constructions above rely on complex-valued parameters.
For finite real parameters in the standard RBM amplitude, the exponential prefactor and every factor \(2\cosh(b_\mu+\sum_iW_{i\mu}s_i)\) are strictly positive for every configuration, so exact zeros cannot occur. Complex parameters allow destructive interference and zeros of the hyperbolic cosine.
This distinction concerns the exact constraint constructions; the Jastrow example with real \(J_{ij}\) does not require complex hidden-unit parameters.

\paragraph{Matrix Product States.--}
A different angle is provided by relating matrix product states to neural quantum states: here, we do not explicitly construct the weights and biases of the neural network to achieve certain conditions on $\psi(\mathbf{s})$ as above, but instead use the non-linearities of the neural network to mimic the tensor contractions within the matrix product state. 
Different approaches can be used to represent a given MPS as an NQS: in Ref.~\cite{Huang2021}, a tensor network contraction is expressed as a sum over discrete auxiliary variables, i.e. the hidden variable marginalization of a Boltzmann machine. This can be viewed as the virtual indices of the matrices/tensors in the MPS become the hidden spins in the network. This Boltzmann-machine representation\footnote{Note that this is not a restricted Boltzmann machine.} of the state is efficient in the sense that it has an almost-linear overhead in the number of nonzero MPS parameters.
In a related work \cite{Chen2018}, explicit mappings between tensor networks and restricted Boltzmann machines are constructed, with the important consequence that a non-local restricted Boltzmann machine can correspond to a exponentially growing bond dimension (i.e. not an efficient representation) for the local tensor network.
Beyond marginalizing over hidden units, one can also view the network itself, i.e. the computation of hidden variables throughout the layers, as a form of contraction. In \cite{Sharir2022}, a neural network is constructed such that the layers emulate the tensor contraction.
The network here is viewed as a computational circuit that evaluates the contraction. 
Using this algorithm, efficiently contractible tensor networks can be represented by polynomially sized neural networks, with network size controlled by the contraction complexity.
A conceptually slightly different approach is taken in Ref.~\cite{Wu2023}, where the mapping from an MPS to a recurrent neural network (RNN) is shown. In this case, one can make use of the fact that the left (or right) environment of an MPS can be defined recursively, such that the hidden state of the RNN can be identified with the current MPS boundary matrix. The RNN then updates its memory exactly as the MPS contraction would update the boundary as one moves through the system. The squared MPS bond dimension $\chi^2$ in this case corresponds to the RNN memory size.

A tensor network evaluates \(\psi(\mathbf{s})\) by multiplying tensor entries and summing over shared virtual indices.
These contractions are distinct from taking a tensor product. Neural quantum states evaluate \(\psi(s)\) through a computational graph or through explicit marginalization over hidden variables. The sums over virtual indices can therefore be interpreted as hidden-variable computations, enabling mappings between the two representations.
This enables mappings between the two different representations since contracting over virtual indices can be viewed as a hidden variable computation. 
These results show that, if a quantum many-body state can be expressed as a matrix product state, then there exists an efficient neural quantum state representation of this state. 


\section{Neural-network architectures for quantum states}\label{sec:arch}
The neural network in a neural quantum state is a map from a configuration $s$ to a wavefunction coefficient, $s\mapsto\psi_\theta(s)$. For example, $s=(s_1,\ldots,s_N)$ may represent $N$ spins with $s_i=\pm1$. The central architectural question is which computational operations and connectivity patterns we use to generate this complex-valued function. These choices determine the correlations that can be built into the ansatz efficiently, as well as the computational cost of evaluating $\psi_\theta(s)$ and its derivatives. The preceding exact RBM constructions gave concrete examples of how hidden variables can impose constraints and mediate correlations. We now broaden that intuition: rather than choosing the weights of an RBM to represent a particular state exactly, we ask which structural biases more general networks impose, and how these choices affect a subsequent variational optimization. We first summarize common architectures, and then discuss the additional structure needed for quantum states. For the original neural quantum state proposal, see Ref.~\cite{Carleo2017}.

\subsection{Feed-forward networks and nonlinearities}
A fully connected feed-forward network applies alternating affine transformations and nonlinear activations:
\begin{equation}
 h^{(0)}=s,\qquad z^{(\ell)}=W^{(\ell)}h^{(\ell-1)}+b^{(\ell)},\qquad
 h^{(\ell)}=\sigma\!\left(z^{(\ell)}\right).
\end{equation}
All neurons in one layer can depend on all neurons of the preceding layer. For a fixed architecture, the weights $W^{(\ell)}$ and biases $b^{(\ell)}$ constitute the parameters $\theta$ to be optimized.

\begin{figure}[tbp]
\centering
\resizebox{0.98\linewidth}{!}{%
\begin{tikzpicture}[nqs,x=1cm,y=1cm]

  \node[nqs/note] at (.5,3.6) {Configuration};
  \node[nqs/note] at (3.4,3.6) {Hidden layer};
  \node[nqs/note] at (6.4,3.6) {Hidden layer};
  \node[nqs/note] at (9.5,3.6) {Real outputs};

  \foreach \i/\spin in {
    1/\uparrow,
    2/\downarrow,
    3/\uparrow,
    4/\downarrow
  }{
    \node[nqs/unit] (s\i)
      at (.5,{3.2-.85*\i}) {$\spin$};

    \node[nqs/hidden] (a\i)
      at (3.4,{3.2-.85*\i}) {};

    \node[nqs/hidden] (b\i)
      at (6.4,{3.2-.85*\i}) {};
  }

  \node[nqs/box] (amp) at (9.5,2.15)
    {$A_\theta(s)$};

  \node[nqs/box] (phase) at (9.5,.65)
    {$\phi_\theta(s)$};

  \node[nqs/box,text width=30mm] (out) at (12.9,1.4)
    {$\psi_\theta(s)$\\[4pt]
     $=e^{A_\theta(s)+i\phi_\theta(s)}$};

  \begin{scope}[on background layer]
    \foreach \i in {1,...,4}{
      \foreach \j in {1,...,4}{
        \draw[nqs/edge] (s\i)--(a\j);
        \draw[nqs/edge] (a\i)--(b\j);
      }

      \draw[nqs/edge] (b\i)--(amp);
      \draw[nqs/edge] (b\i)--(phase);
    }
  \end{scope}

  \draw[nqs/arrow] (amp.east)--(out.west);
  \draw[nqs/arrow] (phase.east)--(out.west);

  \node[nqs/note] at (5.5,-.7)
    {Affine maps followed by nonlinear activations};

\end{tikzpicture}%
}
\caption{
A fully connected neural quantum state. Two real output heads produce the log modulus and phase of a complex wavefunction coefficient.
Connections illustrate affine maps; nonlinear activations act in the hidden layers.
}
\label{fig:fully_connected_nqs}
\end{figure}
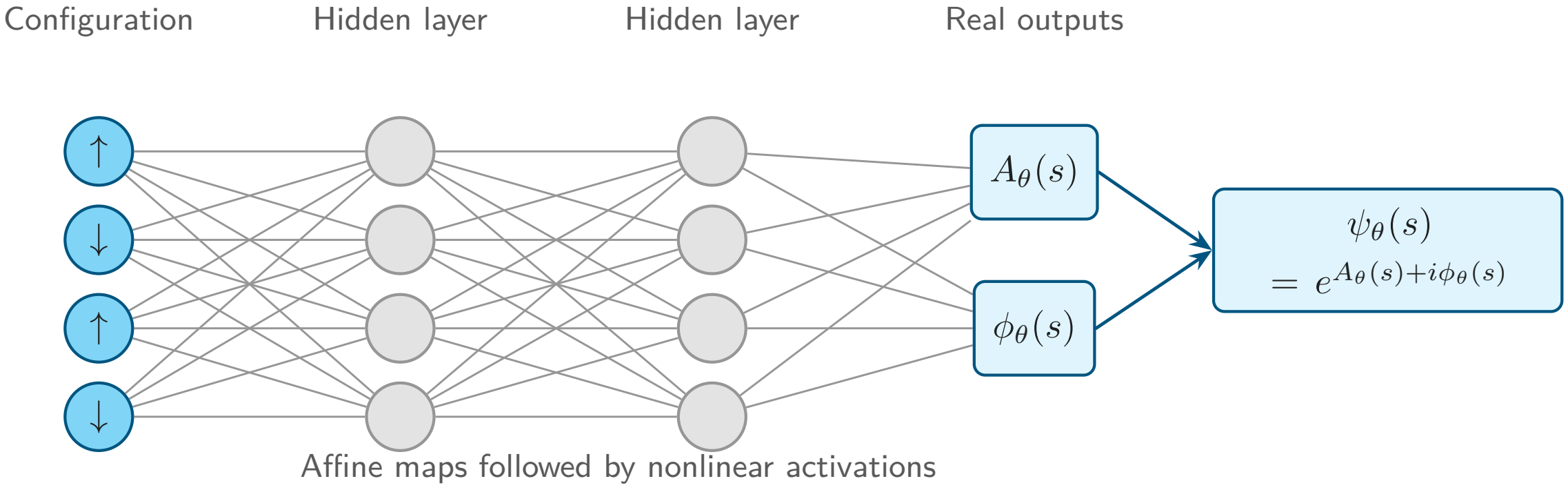

Without nonlinearities, any composition of affine maps is itself an affine map: stacking linear layers alone would therefore not produce a substantially more expressive network. Standard nonlinearities include
\begin{equation}
 \sigma_{\rm sig}(x)=\frac{1}{1+e^{-x}},\quad
 \tanh x,\quad
 \operatorname{ReLU}(x)=\max(0,x),\quad
 \operatorname{GELU}(x)=x\Phi(x),
\end{equation}
where $\Phi$ is the cumulative distribution function of a standard normal variable. Sigmoid and $\tanh$ are smooth but saturate; ReLU is piecewise linear; GELU is a smooth activation widely used in Transformer feed-forward blocks~\cite{HendrycksGimpel2016GELU}. For complex-valued networks the activation and its differentiability must be chosen with care; alternatively, one can use real-valued hidden features and two real outputs for the log magnitude and phase.

For instance, a generic complex wavefunction can be parametrized by two real functions,
\begin{equation}\label{eq:logamp}
 \psi_\theta(s)=\exp\left[A_\theta(s)+i\varphi_\theta(s)\right].
\end{equation}
This ansatz cannot produce an exact zero with finite $A_\theta$; zeros require limits or other output structures (such as determinants or interference). A network with a real, nonnegative amplitude output alone cannot learn a nontrivial sign structure. Furthermore, universal approximation guarantees neither a polynomial parameter count in system size nor successful optimization.

\subsection{Convolutional neural networks}\label{sec:CNN}

A fully connected network treats each input entry as a separate coordinate. For a lattice, however, we often know that nearby degrees of freedom interact and that translations should be treated similarly.
A convolutional neural network (CNN) incorporates these properties through local connectivity and \emph{weight sharing}: the same local transformation is applied at every lattice position.
CNNs have been successfully employed as neural quantum states, including for frustrated quantum magnets \cite{Choo2018,Choo2019J1J2,Lange2024_review}.

\paragraph{Convolutional layers.--}
Consider a one-dimensional lattice with $L$ sites. The feature maps at layer $\ell$ are denoted $h^{(\ell)}_{i,a}$, where $i$ labels the lattice site and $a=1,\ldots,C_\ell$ labels the feature channel.
For a spin-$1/2$ system, the input may simply be $h^{(0)}_{i,1}=s_i$, with $s_i=\pm1$.

A convolutional layer computes
\begin{equation}
\boxed{
h^{(\ell+1)}_{i,a}
=
\sigma\left(
\beta^{(\ell)}_a
+
\sum_{c=1}^{C_\ell}
\sum_{r=-R}^{R}
K^{(\ell)}_{r,ac}\,
h^{(\ell)}_{i+r,c}
\right).
}
\label{eq:cnn_layer}
\end{equation}
Here $K^{(\ell)}_{r,ac}$ is the learned \emph{convolution kernel}: it determines how input channel $c$ at displacement $r$ contributes to output channel $a$. The kernel radius is $R$, corresponding to a kernel width $w=2R+1$. The parameters $\beta^{(\ell)}_a$ are biases, and $\sigma$ is a nonlinear activation function.

Crucially, the kernel coefficients do not depend on the absolute position $i$. The same weights are reused throughout the lattice.

\begin{figure}[tbp]
\centering
\resizebox{0.98\linewidth}{!}{%
\begin{tikzpicture}[nqs,x=1cm,y=1cm]

  \node[nqs/note,anchor=east] at (-.15,2.3)
    {Input};

  \node[nqs/note,anchor=east] at (-.15,0)
    {Features};

  \foreach \i/\spin in {
    1/\uparrow,
    2/\downarrow,
    3/\uparrow,
    4/\uparrow,
    5/\downarrow,
    6/\uparrow,
    7/\downarrow
  }{
    \node[nqs/unit] (s\i)
      at ({.6+1.5*(\i-1)},2.3) {$\spin$};

    \node[nqs/unit] (h\i)
      at ({.6+1.5*(\i-1)},0) {$h_{\i}$};
  }

  \begin{scope}[on background layer]
    \foreach \i/\a/\b in {
      2/1/3,
      3/2/4,
      4/3/5,
      5/4/6,
      6/5/7
    }{
      \foreach \j in {\a,...,\b}{
        \draw[nqs/edge] (s\j)--(h\i);
      }
    }

    \node[
      draw=nqsblue!35,
      fill=nqslight,
      rounded corners=4pt,
      fit=(s3)(s4)(s5),
      inner sep=5pt
    ] {};
  \end{scope}

  \draw[nqs/arrow] (s3)--(h4)
    node[
      pos=.35,left=3pt,
      nqs/note,fill=white,inner sep=1pt
    ] {$K_{-1}$};

  \draw[nqs/arrow] (s4)--(h4)
    node[
      pos=.43,right=3pt,
      nqs/note,fill=white,inner sep=1pt
    ] {$K_0$};

  \draw[nqs/arrow] (s5)--(h4)
    node[
      pos=.35,right=3pt,
      nqs/note,fill=white,inner sep=1pt
    ] {$K_{+1}$};

  \node[nqs/note] at (5.1,3.05)
    {Shared three-site kernel};

  \node[nqs/box] at (5.1,-1.35)
    {$h_i=\sigma\!\left(
      K_{-1}s_{i-1}+K_0s_i+K_{+1}s_{i+1}+\beta
    \right)$};


\end{tikzpicture}%
}
\caption{
A one-dimensional convolution with a shared three-site kernel. The highlighted receptive field produces feature \(h_4\). Neighboring outputs use the same kernel coefficients. Boundary connections are omitted; periodic indexing can be used for a periodic chain.
}
\label{fig:cnn}
\end{figure}
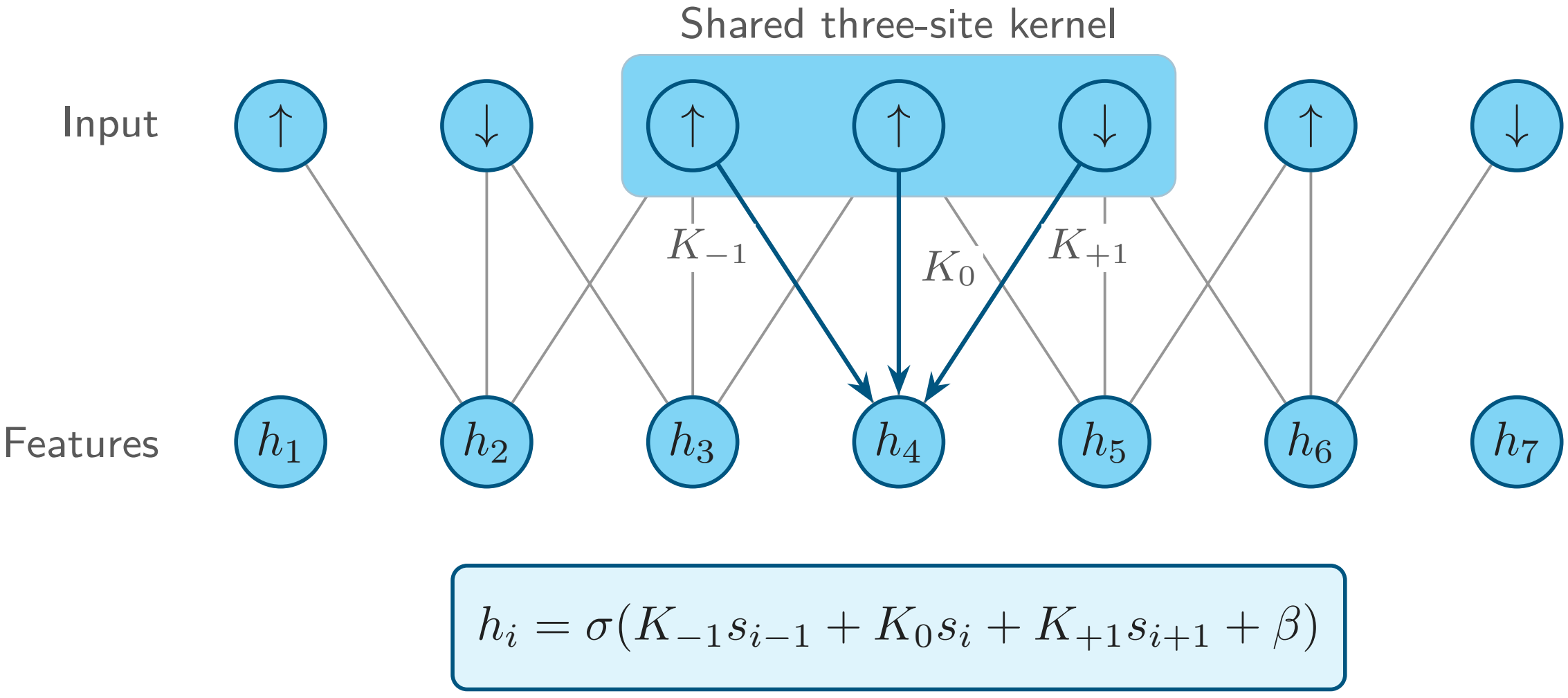

For a single input and output channel with a three-site kernel ($R=1$), the convolution simplifies to
\begin{equation}
h_i(s)=\sigma\left(
K_{-1}s_{i-1}
+K_0s_i
+K_{+1}s_{i+1}
+\beta
\right).
\label{eq:cnn_simple}
\end{equation}
Each output feature depends on the three neighboring spins, as illustrated in Fig.~\ref{fig:cnn}. The kernel weights $K_{-1}$, $K_0$, $K_{+1}$ and the bias $\beta$ are learned during optimization, but are shared across all lattice positions.

By stacking convolutional layers, the receptive field grows: features in deeper layers depend on increasingly large neighborhoods of the original input. For $D$ convolutional layers of radius $R$ and unit stride, the receptive field extends over at most $1+2RD$ sites, up to the system size. In two dimensions, the kernel extends over a set of lattice displacement vectors rather than a one-dimensional interval.

\paragraph{Translation equivariance and invariance.--}
An important property of CNNs is that weight sharing naturally enforces \emph{translation equivariance}. To see this, consider again the one-dimensional convolution in Eq.~\eqref{eq:cnn_simple}.

Let $T$ translate a spin configuration by one site, such that $(Ts)_i=s_{i-1}$. Applying the CNN to the translated configuration gives
\begin{align}
h_i(Ts)
&=\sigma\left(
\sum_{r=-R}^{R}K_r(Ts)_{i+r}+\beta
\right)\nonumber\\
&=\sigma\left(
\sum_{r=-R}^{R}K_r s_{i+r-1}+\beta
\right)\nonumber\\
&=h_{i-1}(s).
\end{align}
Thus,
\begin{equation}
\boxed{h(Ts)=T h(s).}
\end{equation}

This property is called \emph{equivariance}: translating the input translates the output feature map in the same way. It does not mean that the features remain unchanged.

Equivariance is useful because the network learns the same features everywhere in the system. For example, a kernel that detects a particular local spin pattern detects it independently of its absolute position. A fully connected network with independent weights at each position does not have this property built in.

Translation equivariance originates from weight sharing, not from locality. Even a kernel extending over the entire lattice remains translation equivariant if its weights depend only on relative positions.

For a quantum state, we often want the final wavefunction coefficient to be \emph{invariant} under translations,
\begin{equation}
\boxed{\psi_\theta(Ts)=\psi_\theta(s).}
\end{equation}
Equivariance of the feature maps does not automatically imply invariance of the scalar wavefunction. An appropriate readout is required.

For example, consider global sum pooling of the final feature map,
\begin{equation}
H_a(s)=\sum_i h^{(D)}_{i,a}(s).
\end{equation}
Since a translation simply permutes the lattice positions,
\begin{equation}
H_a(Ts)=\sum_i h^{(D)}_{i-1,a}(s)=H_a(s).
\end{equation}
Any scalar function of these pooled features is therefore translation invariant. In particular, an NQS defined through
\begin{equation}
\log\psi_\theta(s)=f_\theta(H_1(s),H_2(s),\ldots)
\end{equation}
automatically satisfies $\psi_\theta(Ts)=\psi_\theta(s)$.

\paragraph{Nonzero momentum.--}
More generally, a translation eigenstate with momentum $k$ transforms by a phase. With the convention $(Ts)_i=s_{i-1}$, we write
\begin{equation}
\psi_{\theta,k}(Ts)=e^{-ik}\psi_{\theta,k}(s),
\end{equation}
where $k=2\pi n/L$ for a periodic chain.

A Fourier-weighted readout selects a definite crystal momentum. This is the translation-group version of the character-weighted readouts used in group-equivariant neural quantum states
\cite{RothMacDonald2021GCNN,RothSzaboMacDonald2023}:
This transformation property can also be implemented directly through the readout of an equivariant CNN, using Fourier-weighted pooling:
\begin{equation}
\boxed{
H_{k,a}(s)=
\sum_{i=0}^{L-1}e^{-iki}h^{(D)}_{i,a}(s).
}
\label{eq:cnn_fourier_pool}
\end{equation}
Indeed,
\begin{align}
H_{k,a}(Ts)
&=\sum_i e^{-iki}h^{(D)}_{i-1,a}(s)
\nonumber\\
&=e^{-ik}\sum_j e^{-ikj}h^{(D)}_{j,a}(s)
\nonumber\\
&=e^{-ik}H_{k,a}(s).
\end{align}
Consequently, a wavefunction of the form
\begin{equation}
\psi_{\theta,k}(s)=
\sum_a w_a H_{k,a}(s)
\end{equation}
has the desired momentum by construction. For $k=0$, Fourier-weighted pooling reduces to ordinary sum pooling.

Note that Fourier pooling must be compatible with the final wavefunction parametrization. In particular, setting
$\log\psi_{\theta,k}(s)=H_{k,a}(s)$
and exponentiating does \emph{not} produce the required momentum transformation law, since generally
$\exp(e^{-ik}H)\neq e^{-ik}\exp(H)$.

One possibility is therefore to use the Fourier-pooled features directly as wavefunction amplitudes. Alternatively, one can combine a momentum-carrying factor with an invariant correlation factor,
\begin{equation}
\boxed{
\psi_{\theta,k}(s)=
\left(\sum_a w_a H_{k,a}(s)\right)
\exp[g_\theta(s)],
}
\end{equation}
where $g_\theta(Ts)=g_\theta(s)$.

This illustrates that translation-equivariant features can be used to construct wavefunctions in different momentum sectors through suitable readout operations. More general spatial symmetries can be incorporated using group-equivariant CNNs, as demonstrated in NQS calculations for frustrated quantum magnets
\cite{RothMacDonald2021GCNN,RothSzaboMacDonald2023}.

\paragraph{Computational cost.--}
Weight sharing also makes CNNs computationally efficient. For a one-dimensional convolution with $L$ sites, kernel width $w=2R+1$,
$C_{\mathrm{in}}$ input channels, and
$C_{\mathrm{out}}$ output channels, the number of trainable parameters is
\begin{equation}
N_{\mathrm{par}}
=w C_{\mathrm{in}}C_{\mathrm{out}}
+C_{\mathrm{out}}.
\end{equation}
Crucially, this number is independent of the number of lattice sites $L$.

The cost of evaluating one convolutional layer using direct convolution scales as
\begin{equation}
\mathcal O\left(
Lw C_{\mathrm{in}}C_{\mathrm{out}}
\right).
\end{equation}
For fixed kernel size and channel numbers, the evaluation cost therefore grows linearly with system size.

By comparison, a fully connected layer mapping $L$ input features to $L$ output features generally requires $\mathcal O(L^2)$ parameters and operations.

Global sum pooling or Fourier-weighted pooling of the final feature maps requires only $\mathcal O(LC_{\mathrm{out}})$ operations for a single chosen momentum, and therefore does not change the leading scaling of a fixed-width CNN with local kernels.

On a two-dimensional lattice, the same argument applies with $L$ replaced by the total number of sites and $w$ by the number of positions covered by the two-dimensional kernel.

The practical tradeoff is that a CNN with small kernels and finite depth initially has access only to local information.
Long-range correlations can be incorporated through increasing depth, dilated convolutions, global operations, or other architectural modifications. Thus CNNs provide an efficient way to exploit locality and spatial symmetries, but their connectivity also introduces an inductive bias that may or may not be appropriate for the quantum state of interest.

\subsection{Transformers}

While CNNs exchange information through fixed, spatially shared kernels, Transformers use \emph{attention} to exchange information between different lattice sites, with weights that depend on the input configuration itself. The attention mechanism was introduced in Ref.~\cite{Vaswani2017Attention} and has since been adapted to neural quantum states, e.g.~in Ref.~\cite{ZhangDiVentra2023TQS}.

\paragraph{Input embeddings.--}
A Transformer operates on a sequence of feature vectors, called \emph{tokens}. For a spin-$1/2$ system, we can associate one token with each lattice site, starting from the spin variables $s_i=\pm1$. Each spin is mapped to a learned $d$-dimensional embedding vector, for example through
\begin{equation}
    x_i = w_{\mathrm{emb}}s_i+b_{\mathrm{emb}}+p_i,
    \qquad x_i\in\mathbb{R}^d.
\end{equation}
Here $w_{\mathrm{emb}}$ and $b_{\mathrm{emb}}$ are learned $d$-dimensional vectors, while $p_i$ contains information about the spatial position of site $i$. Equivalently, one can use one-hot-encoded spins and a learned embedding matrix.

The embedded tokens are collected into a matrix $X\in\mathbb{R}^{T\times d}$, where $T$ is the number of tokens.
For one token per lattice site, $T=L$, the number of sites.

The absolute positional encoding $p_i$ may be fixed, for example using sinusoidal functions, or learned \cite{Vaswani2017Attention}. Alternatively, relative positions can enter the attention scores directly, as illustrated below.

\paragraph{Self-attention.--}
For each token $x_i$, we construct three vectors,
\begin{equation}
    q_i=W_Qx_i,\qquad
    k_i=W_Kx_i,\qquad
    v_i=W_Vx_i,
\end{equation}
called the \emph{query}, \emph{key}, and \emph{value}. The query and key vectors determine how strongly two tokens interact, while the value vectors contain the information that is exchanged.

\begin{figure}[tbp]
\centering
\resizebox{0.98\linewidth}{!}{%
\begin{tikzpicture}[nqs,x=1cm,y=1cm]

  \foreach \i/\spin in {
    1/\uparrow,
    2/\downarrow,
    3/\uparrow,
    4/\uparrow,
    5/\downarrow
  }{
    \node[nqs/unit] (s\i)
      at ({.6+2.25*(\i-1)},3.2) {$\spin$};

    \node[nqs/smallbox] (x\i)
      at ({.6+2.25*(\i-1)},1.7) {$x_{\i}$};

    \draw[nqs/arrow] (s\i)--(x\i);
  }

  \node[nqs/note,anchor=west] at (10.4,3.2)
    {Spins};

  \node[
    nqs/note,anchor=west,text width=23mm
  ] at (10.4,1.7)
    {Embedded tokens};

  \node[nqs/box,text width=40mm] (z) at (5.1,-.75)
    {$\displaystyle z_3=\sum_j a_{3j}v_j$};

  \draw[nqs/arrow,line width=.7pt]
    (x1.south)--(z.north west);

  \draw[nqs/arrow,line width=1.5pt]
    (x2.south)--(z.north);

  \draw[nqs/arrow,line width=.9pt]
    (x3.south)--(z.north);

  \draw[nqs/arrow,line width=2pt]
    (x4.south)--(z.north);

  \draw[nqs/arrow,line width=.6pt]
    (x5.south)--(z.north east);

\end{tikzpicture}%
}
\caption{
Self-attention illustrated for receiving token 3. Embedded tokens supply queries, keys, and values. The attention weights depend on the input configuration and determine the weighted sum of values.
Only one attention head and one receiving token are shown.
}
\label{fig:self_attention}
\end{figure}
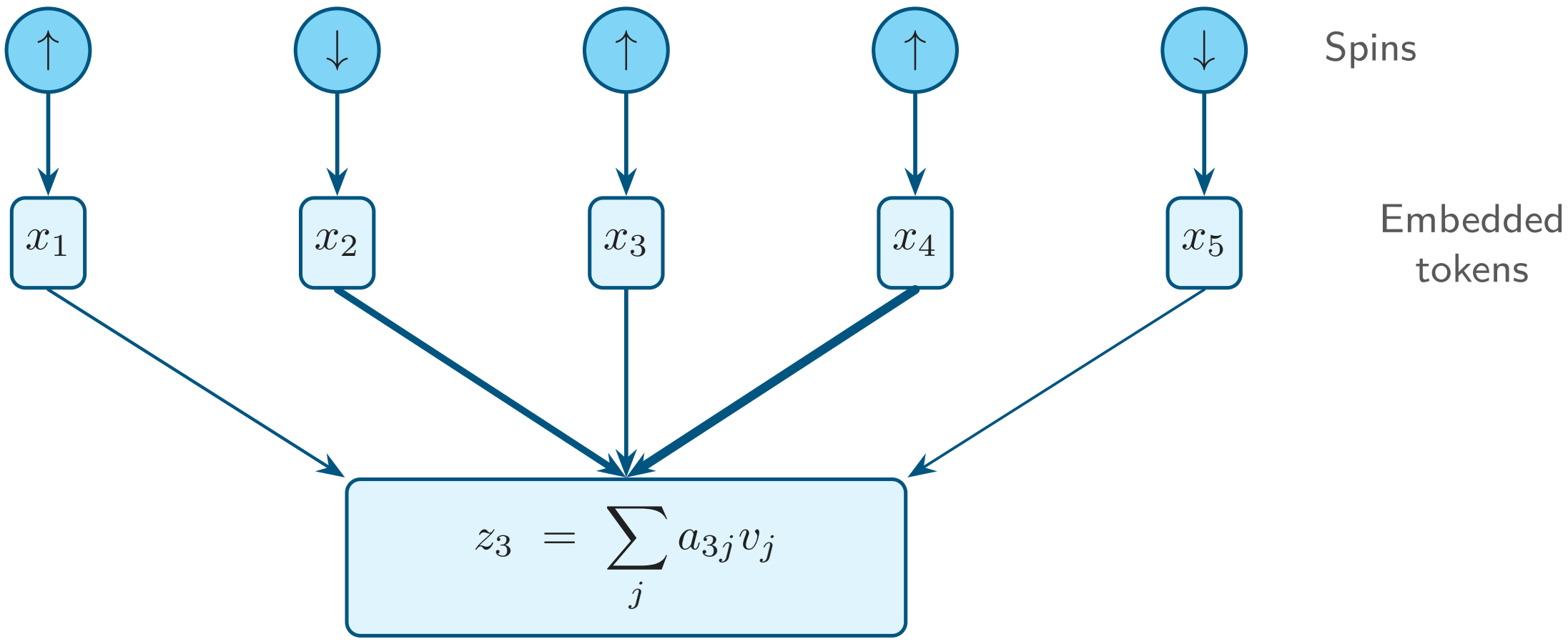

For a given token $i$, the attention weights are
\begin{equation}
    a_{ij}=
    \frac{\exp(q_i\cdot k_j/\sqrt{d_k})}
    {\sum_{m=1}^{T}\exp(q_i\cdot k_m/\sqrt{d_k})},
    \label{eq:attention_weights}
\end{equation}
where $d_k$ is the dimension of the query and key vectors. The softmax normalizes the weights separately for each receiving token $i$, such that $\sum_j a_{ij}=1$. The updated token representation is then
\begin{equation}
    \boxed{z_i=\sum_{j=1}^{T}a_{ij}v_j.}
    \label{eq:attention_token}
\end{equation}
Thus, each token receives a weighted combination of the information from all other tokens, as illustrated in Fig.~\ref{fig:self_attention}.

Collecting the queries, keys, and values into matrices $Q$, $K$, and $V$, the same operation can be written as 
\begin{equation}
    \operatorname{Attention}(X)
    =\operatorname{softmax}\left(
    \frac{QK^\top}{\sqrt{d_k}}+M
    \right)V.
    \label{eq:transformer_attention}
\end{equation}
Here the softmax acts independently on each row of the $T\times T$ matrix of attention scores, and $M$ is an optional attention mask. In particular, a causal mask can restrict each token to information from preceding sites, as needed for autoregressive sampling.

Relative positional information can for example be included through a learned bias $b_\delta$ in the attention scores,
\begin{equation}
  a_{ij}
  =\frac{\exp\!\left(q_i\cdot k_j/\sqrt{d_k}
                    +b_{\delta_{ij}}+M_{ij}\right)}
         {\sum_m\exp\!\left(q_i\cdot k_m/\sqrt{d_k}
                    +b_{\delta_{im}}+M_{im}\right)},
  \qquad \delta_{ij}=\mathbf r_i-\mathbf r_j.
\end{equation}
On a periodic lattice, displacements are understood modulo the lattice periods. Sharing the same bias for equal displacements supplies spatial information without selecting an absolute origin. More general relative-position schemes also modify the keys or values
\cite{Shaw2018RelativePosition}.

Unlike convolutional kernels, the attention weights $a_{ij}$ depend on the input configuration. Moreover, full attention enables information exchange between arbitrarily distant lattice sites within a single layer.
\emph{Multi-head attention} uses several sets of queries, keys, and values in parallel, allowing the network to learn different patterns of correlations.

\paragraph{Transformer blocks.--}
A Transformer block combines attention with a small feed-forward network applied independently to every token:
\begin{equation}
    \operatorname{FFN}(z_i)
    =W_2\,\sigma(W_1z_i+b_1)+b_2.
\end{equation}
The same weights are used at every position. Although attention is already nonlinear through the softmax, the feed-forward network provides additional nonlinear processing of the collected information.
A common activation is the Gaussian Error Linear Unit, $\operatorname{GELU}(x)=x\Phi(x)$, where $\Phi$ is the standard normal cumulative distribution function \cite{HendrycksGimpel2016GELU}.

Modern Transformers also use \emph{residual connections}, which add the input of a layer to its output, $x\mapsto x+f(x)$, together with layer normalization. Residual connections facilitate the optimization of deep networks by allowing information and gradients to propagate more easily through successive layers.

\paragraph{Computational cost.--}
For $T$ tokens, full attention computes $T^2$ query-key scores. The attention matrix has dimensions $T\times T$, while the value matrix has dimensions $T\times d_v$. Their multiplication therefore requires $\mathcal O(T^2d_v)$ operations. Including the linear projections and feed-forward network, the cost of a standard Transformer block scales approximately as
\begin{equation}
    \boxed{\mathcal O(Td^2+T^2d),}
\end{equation}
assuming a fixed ratio between the different feature dimensions. At fixed network width, full attention therefore scales quadratically with the number of tokens, compared with the linear scaling of a local CNN. Standard attention also requires $\mathcal O(T^2)$ memory to store the attention weights explicitly, although memory-efficient implementations can avoid this storage.

Transformers thus provide a flexible mechanism for global, configuration-dependent information exchange, at the price of a higher computational cost than local convolutions. As with other neural-network architectures, this flexibility does not by itself guarantee efficient representation or optimization of a given many-body state.

\subsection{Vision Transformers}

Vision Transformers (ViTs) were originally developed for image recognition~\cite{Dosovitskiy2021ViT}. The central idea is to divide an image into patches and treat each patch as a token. The same construction can be applied to a quantum many-body system on a lattice: instead of assigning one token to each spin, we group neighboring spins into patches.

Consider a lattice with $N$ spin-$1/2$ sites, divided into patches of $P$ spins each. We divide a lattice with $N$ spin-$1/2$ degrees of freedom in the $\sigma^z$ basis into patches of $P$ spins each, where each patch is represented by $u_\alpha\in\{-1,+1\}^{P}$. Each patch is mapped to a learned real-valued token $x_\alpha\in\mathbb R^d$ through a learned linear
projection,
\begin{equation}
\boxed{
x_\alpha =
W_{\mathrm{patch}}u_\alpha
+b_{\mathrm{patch}}+p_\alpha,
}
\label{eq:vit_embedding}
\end{equation}
where $W_{\mathrm{patch}}\in\mathbb{R}^{d\times P}$ and $b_{\mathrm{patch}}\in\mathbb{R}^d$ are learned parameters, and $p_\alpha$ provides positional information.

This is the same embedding operation introduced for ordinary Transformers, except that the input now contains $P$ spins rather than a single spin. The positional encoding $p_\alpha$ identifies the location of the patch on the lattice, while the ordering of the components in $u_\alpha$ distinguishes the positions of spins within the patch. Positional encodings may be fixed or learned, or relative positional information may be incorporated directly into attention, as discussed above.

\begin{figure}[tbp]
\centering
\resizebox{0.98\linewidth}{!}{%
\begin{tikzpicture}[nqs,x=1cm,y=1cm]

  \foreach \px/\py/\col in {
    0/0/nqsblue,
    1/0/nqsteal,
    0/1/nqsteal,
    1/1/nqsblue}{
    \fill[\col!8,rounded corners=2pt]
      ({1.02*\px-.04},{1.02*\py-.04})
      rectangle
      ({1.02*\px+.96},{1.02*\py+.96});

    \draw[\col!55,rounded corners=2pt]
      ({1.02*\px-.04},{1.02*\py-.04})
      rectangle
      ({1.02*\px+.96},{1.02*\py+.96});
  }

  \foreach \x/\y/\spin in {
    .2/.2/\uparrow,
    .7/.2/\downarrow,
    1.22/.2/\downarrow,
    1.72/.2/\uparrow,
    .2/.7/\downarrow,
    .7/.7/\uparrow,
    1.22/.7/\uparrow,
    1.72/.7/\uparrow,
    .2/1.22/\uparrow,
    .7/1.22/\uparrow,
    1.22/1.22/\downarrow,
    1.72/1.22/\downarrow,
    .2/1.72/\downarrow,
    .7/1.72/\uparrow,
    1.22/1.72/\uparrow,
    1.72/1.72/\downarrow
  }{
    \node[font=\small] at (\x,\y) {$\spin$};
  }

  \node[nqs/note,text width=25mm] at (.95,-.65)
    {Spin configuration\\four patches};

  \foreach \i/\y in {
    1/2.3,
    2/1.4,
    3/.5,
    4/-.4
  }{
    \node[nqs/smallbox,minimum width=9mm]
      (u\i) at (3.45,\y) {$u_{\i}$};

    \node[nqs/smallbox,minimum width=9mm]
      (x\i) at (6,\y) {$x_{\i}$};

    \draw[nqs/arrow] (u\i)--(x\i)
      node[midway,above=4pt,nqs/note]
      {$W_{\mathrm{patch}}$};
  }

  \draw[nqs/arrow] (1,1.95)--(u1.west);
  \draw[nqs/arrow] (2,1.5)--(u2.west);
  \draw[nqs/arrow] (1,.5)--(u3.west);
  \draw[nqs/arrow] (2,0)--(u4.west);

  \node[nqs/note,text width=21mm] at (3.45,-1.15)
    {Flattened\\patch vectors};

  \node[nqs/note,text width=21mm] at (6,-1.15)
    {Embedded\\tokens};

  \node[
    nqs/box,
    text width=24mm,
    minimum height=24mm
  ] (tr) at (9,.95)
    {Transformer\\[4pt]attention + FFN};

  \foreach \i in {1,...,4}{
    \draw[nqs/arrow] (x\i.east)--(tr.west);
  }

  \node[nqs/box,text width=15mm]
    (psi) at (12.2,.95) {$\psi_\theta(s)$};

  \draw[nqs/arrow] (tr)--(psi);

  \node[nqs/note] at (12.2,1.9)
    {Readout};

  \node[nqs/note,text width=29mm] at (9,-1.15)
    {Information exchange\\between patches};

  \node[nqs/box] at (6.5,-2.5)
    {$x_\alpha
      =W_{\mathrm{patch}}u_\alpha
       +b_{\mathrm{patch}}+p_\alpha$};

\end{tikzpicture}%
}
\caption{
Vision Transformer for a lattice spin configuration. Four \(2\times2\) patches are flattened and embedded using shared parameters. Transformer blocks exchange information between patch tokens, and a scalar readout produces the wavefunction coefficient.
Patch ordering and positional information are architectural choices.
}
\label{fig:vit}
\end{figure}
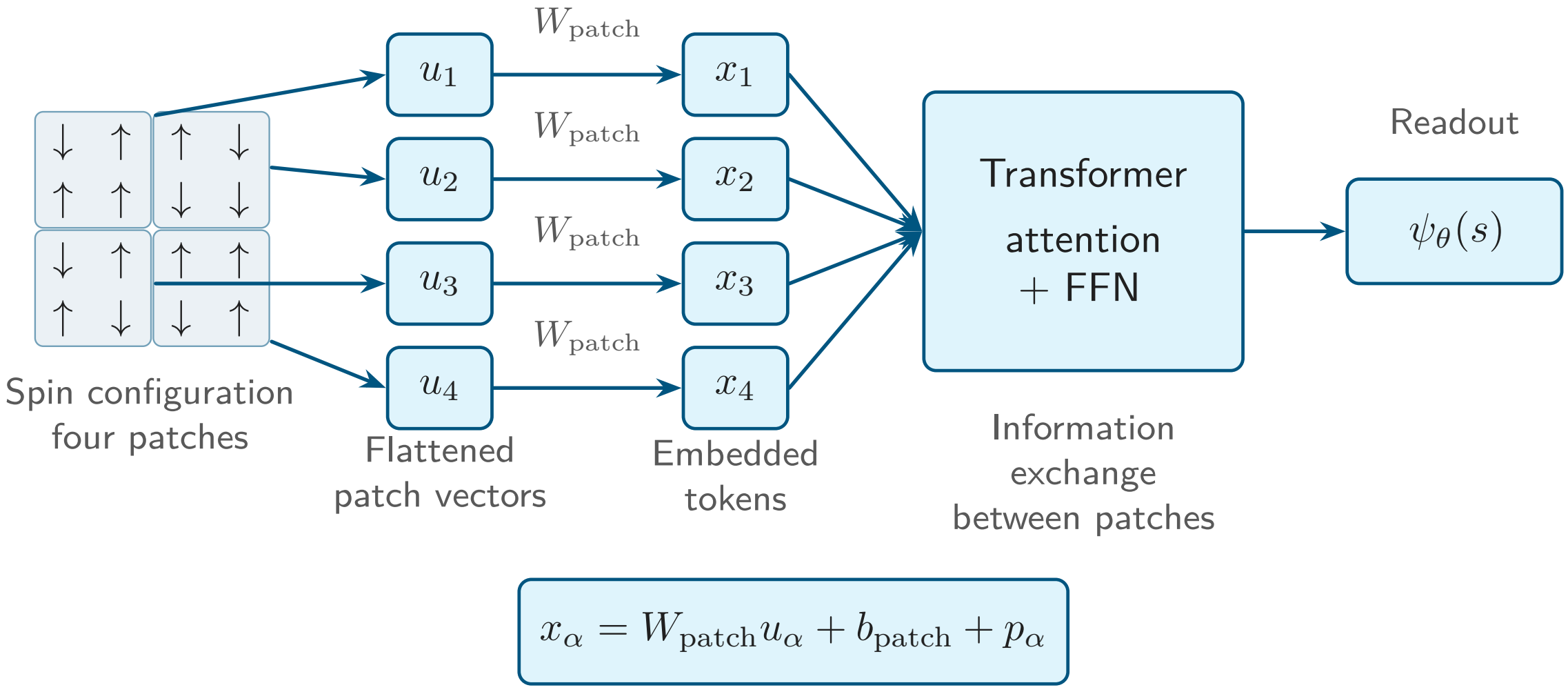

The resulting sequence of $T=N/P$ embedded tokens is processed by the usual Transformer layers, see Fig.~\ref{fig:vit}. A final readout maps the processed tokens to the wavefunction coefficient
$\psi_\theta(\mathbf{s})$.

\paragraph{Symmetries.--}
An ordinary ViT does not automatically preserve the translation symmetry of the underlying lattice. In particular, fixed patch boundaries distinguish positions within a patch from positions between patches: translations by a full patch width map patches onto patches, whereas translations by a single lattice spacing generally change the patch decomposition. Absolute positional encodings can additionally break translation equivariance. Symmetry-aware architectures can address these issues, for example through relative positional information and appropriately equivariant constructions. We will discuss symmetry enforcement more generally in Sec.~\ref{sec:TrainAndDesign}.

\paragraph{Computational cost.--}
Patching reduces the number of tokens from $N$ (individual spins) to $T=N/P$. The cost of a standard Transformer block therefore changes from
\begin{equation}
\mathcal O(Nd^2+N^2d)
\end{equation}
to
\begin{equation}
\boxed{
\mathcal O\left(
\frac{N}{P}d^2+
\frac{N^2}{P^2}d
\right).
}
\end{equation}
In particular, the quadratic attention contribution is reduced by a factor $P^2$. The initial patch projection additionally costs $\mathcal O(Nd)$ operations for scalar spin inputs.

For example, on a $16\times16$ spin lattice, using $4\times4$ patches reduces the number of tokens from $256$ to $16$, and the number of attention-matrix elements from $256^2$ to $16^2$. This can substantially reduce the computational cost of large two-dimensional systems.

The tradeoff is that the Transformer now operates on groups of spins rather than individual sites. For non-autoregressive NQS, the patch embedding itself remains inexpensive. In autoregressive architectures, however, directly representing a conditional probability distribution over all $2^P$ configurations of a patch can introduce an exponential cost in patch size.

Vision Transformer wavefunctions have been successfully applied to frustrated quantum spin systems~\cite{Viteritti2023ViT}. Patched autoregressive Transformers have also been developed for variational Monte Carlo, with architectural modifications that enable the efficient treatment of larger patches \cite{Sprague2024Patched}.

\subsection{Autoregressive architectures and direct sampling}\label{sec:Autoregressive}

So far, we have mapped an input configuration $\mathbf{s}$ to its wavefunction coefficient $\psi_\theta(\mathbf{s})$. To evaluate observables, we need to sample configurations according to the Born-rule probability distribution $p_\theta(\mathbf{s})\propto|\psi_\theta(\mathbf{s})|^2$.
For a general NQS, direct sampling from this distribution is difficult, since the normalization involves a sum over exponentially many configurations. We therefore typically resort to Markov chain Monte Carlo, which only requires ratios of wavefunction amplitudes.

Autoregressive architectures provide an alternative: rather than representing the joint probability distribution directly, they parametrize it as a product of conditional probabilities. For any normalized probability distribution over discrete degrees of freedom, the chain rule gives
\begin{equation}
p_\theta(s_1,\ldots,s_N)
=\prod_{i=1}^N
p_\theta(s_i\mid s_1,\ldots,s_{i-1}).
\end{equation}
The key idea is to construct a neural network that directly outputs each conditional probability distribution, which can be normalized locally. For spin-$1/2$ systems, this only requires normalizing over the two possible outcomes, $s_i=\pm1$. One can then generate configurations sequentially, sampling one spin after another, without requiring Markov chain Monte Carlo \cite{Sharir2020Autoregressive,HibatAllah2020RNN}.

\paragraph{Wavefunction amplitudes and phases.--}
For a quantum state, we need not only the probability distribution but also the complex phases of the wavefunction. A normalized autoregressive wavefunction can be parametrized as
\begin{equation}
\boxed{
\psi_\theta(\mathbf{s})
=
\prod_{i=1}^N
\sqrt{p_\theta(s_i\mid s_{<i})}\,
e^{i\phi_{\theta,i}(s_i\mid s_{<i})},
}
\label{eq:autoregressive}
\end{equation}
where $s_{<i}=(s_1,\ldots,s_{i-1})$.
Provided that each conditional probability is normalized, $\sum_{s_i}p_\theta(s_i\mid s_{<i})=1$, the resulting wavefunction satisfies
\begin{equation}
\sum_{\mathbf{s}}|\psi_\theta(\mathbf{s})|^2=1.
\end{equation}

In practice, the network commonly produces two outputs for each possible local spin value: a probability and a phase. The probabilities are normalized using a softmax, while the phases can be parametrized by a separate real-valued output head. The total phase is then $\phi_\theta(\mathbf{s})=\sum_i\phi_{\theta,i}(s_i\mid s_{<i})$.
The two outputs typically share the same underlying network and are optimized together. This separation is useful because normalization constrains only the probabilities, while the relative phases must be learned independently to represent a general quantum state
\cite{Sharir2020Autoregressive,HibatAllah2020RNN}.
For a real, positive wavefunction, the phase output can be omitted.

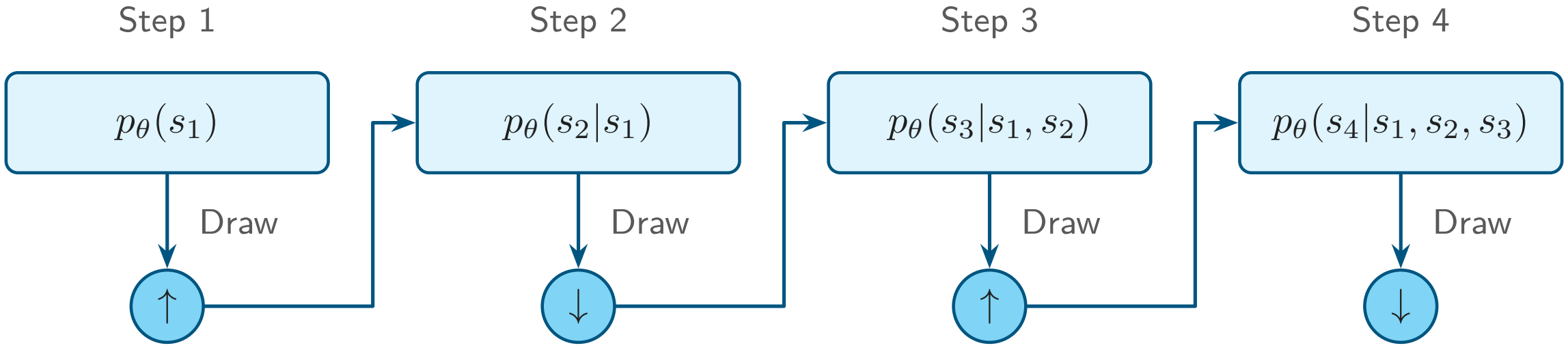
\begin{figure}[tbp]
\centering
\resizebox{0.98\linewidth}{!}{%
\begin{tikzpicture}[nqs,x=1cm,y=1cm]

  \foreach \i/\cond/\spin in {
    1/{p_\theta(s_1)}/\uparrow,
    2/{p_\theta(s_2|s_1)}/\downarrow,
    3/{p_\theta(s_3|s_1,s_2)}/\uparrow,
    4/{p_\theta(s_4|s_1,s_2,s_3)}/\downarrow
  }{
    \node[nqs/box,minimum width=29mm]
      (p\i) at ({1.45+3.7*(\i-1)},1.3)
      {$\cond$};

    \node[nqs/unit]
      (s\i) at ({1.45+3.7*(\i-1)},-.35)
      {$\spin$};

    \draw[nqs/arrow] (p\i)--(s\i)
      node[midway,right=4pt,nqs/note] {Draw};

    \node[nqs/note]
      at ({1.45+3.7*(\i-1)},2.2)
      {Step \i};
  }

  \foreach \i/\j in {1/2,2/3,3/4}{
    \draw[nqs/arrow]
      (s\i.east)
      -- ({1.45+3.7*(\i-1)+1.85},-.35)
      |- (p\j.west);
  }

\end{tikzpicture}%
}
\caption{
Autoregressive sampling from normalized conditional distributions.
Each sampled spin extends the prefix used in the next step.
Repeating the full sequence with fresh random draws yields independent configurations for fixed network parameters.
}
\label{fig:autoregressive_sampling}
\end{figure}

\paragraph{Global constraints and symmetries.--}
Certain global quantum-number constraints can be imposed directly during sampling. For example, when working at fixed total magnetization, the conditional probabilities can be masked such that spin choices which would make the required final magnetization impossible receive zero probability. The remaining probabilities are then renormalized locally.

This ensures that every generated configuration belongs to the desired magnetization sector, without rejecting samples after generation. The same idea extends to particle-number conservation and more general combinations of quantum-number constraints \cite{HibatAllah2020RNN,Morawetz2021U1RNN,
Malyshev2023QuantumNumberSymmetries}.

Such constraints on the allowed configurations
should be distinguished from imposing spatial
symmetry transformation laws on the wavefunction,
such as a prescribed lattice momentum. The latter
generally requires additional architectural
considerations.

\paragraph{Autoregressive Transformers.--}
Autoregressive factorization is not tied to a particular neural-network architecture. It can be implemented using recurrent neural networks, masked feed-forward networks, or Transformers with causal attention masks. In the latter case, the conditional distribution for site $i$ depends only on preceding sites, while attention permits information exchange across the entire previously generated configuration.

To represent \(p_\theta(s_i|s_{<i})\), the prediction of \(s_i\) must not depend on \(s_i\) or on later spins through any path in the network. A common Transformer convention shifts the inputs by one position: a start token predicts \(s_1\), the token containing \(s_1\) predicts \(s_2\), and so on.
Causal attention then permits each output to depend only on the required prefix. The shift is important because residual connections would otherwise pass the current input spin directly to its own prediction.

Autoregressive Transformers have been applied, for example, to quantum spin systems and Rydberg atom arrays, including patched architectures designed to reduce computational costs
\cite{ZhangDiVentra2023TQS,Sprague2024Patched}.
Physics-informed autoregressive Transformers have also been developed for electronic quantum states \cite{Sobral2025}.

The main advantage of autoregressive NQS is that they provide exactly normalized wavefunctions and independent samples without Markov-chain autocorrelations. However, generating a configuration requires sequential sampling, which limits parallelization. In causally masked Transformers, the attention keys and values of previously generated tokens can be cached in each layer during sequential sampling, avoiding their repeated computation. 
Such key--value (KV) caching has been explicitly employed in autoregressive NQS for quantum chemistry \cite{Shang2025QiankunNet,Wu2025FastScalable}. Thus, autoregressive models trade the difficulties of Markov-chain sampling for a structured, sequential generation procedure.

\paragraph{Which architecture should we choose?}
There is no universally optimal architecture. CNNs provide strong local inductive biases and useful parameter sharing; Transformers permit global, input-dependent information exchange; autoregressive structures make sampling particularly convenient; and a physically motivated output layer (such as a determinant) can encode constraints or sign structures that would otherwise be difficult to learn. The most successful choice depends on system geometry, symmetries, the target wavefunction, and the computational budget. We will revisit these issues when discussing entanglement and trainability.

\section{Training neural quantum states}\label{sec:Training}

In order to represent a desired quantum state, we need to find the best variational parameters $\theta$ for the problem at hand. The procedure of optimizing these parameters is often referred to as training, and typically consists of an iterative procedure, where the parameters are changed by some small amount $\delta \theta$ in each training step.  
Given the representation we have (configuration in, wavefunction coefficient out), everything is based on samples from the quantum many-body state \cite{Sorella1998,Becca_Sorella_2017,Carleo2017}. 

Below, we first outline how to evaluate observables using samples from the probability distribution defined by our neural quantum state. This constitutes the main tool required to implement the variational Monte Carlo (VMC) method. The core objective of VMC is to optimize the parameters $\theta$ of a trial wavefunction $|\psi_{\theta}\rangle$ in order to find the best possible
approximation to our target state, e.g. the ground state of a given Hamiltonian. The same variational framework can be used for several tasks. In ground-state searches, one minimizes the variational energy. In real- or imaginary-time evolution, one updates the parameters such that the variational state follows the projected time-dependent Schrödinger equation. If a target state is known, one may instead minimize the infidelity, and if measurement data are available, one can train the NQS by state reconstruction. 
Beyond pure-state wavefunctions, neural networks can also be
used to parametrize density matrices, for example through
purification with auxiliary degrees of freedom. Such neural
density operators have been applied to mixed-state
reconstruction, finite-temperature quantum states, and
open-system dynamics, see Refs.~\cite{TorlaiMelko2018,NagySavona2019,NomuraYoshiokaNori2021} for early examples.
In the following, we restrict ourselves to pure states.
For pure-state VMC, the central computational ingredients
are wavefunction ratios, Monte Carlo samples, and
logarithmic derivatives of the wavefunction with respect
to its variational parameters.

\subsection{Variational Monte Carlo}
\index{Variational Monte Carlo}

\begin{figure}[t!]
 \centering
 \includegraphics[width=0.8\textwidth]{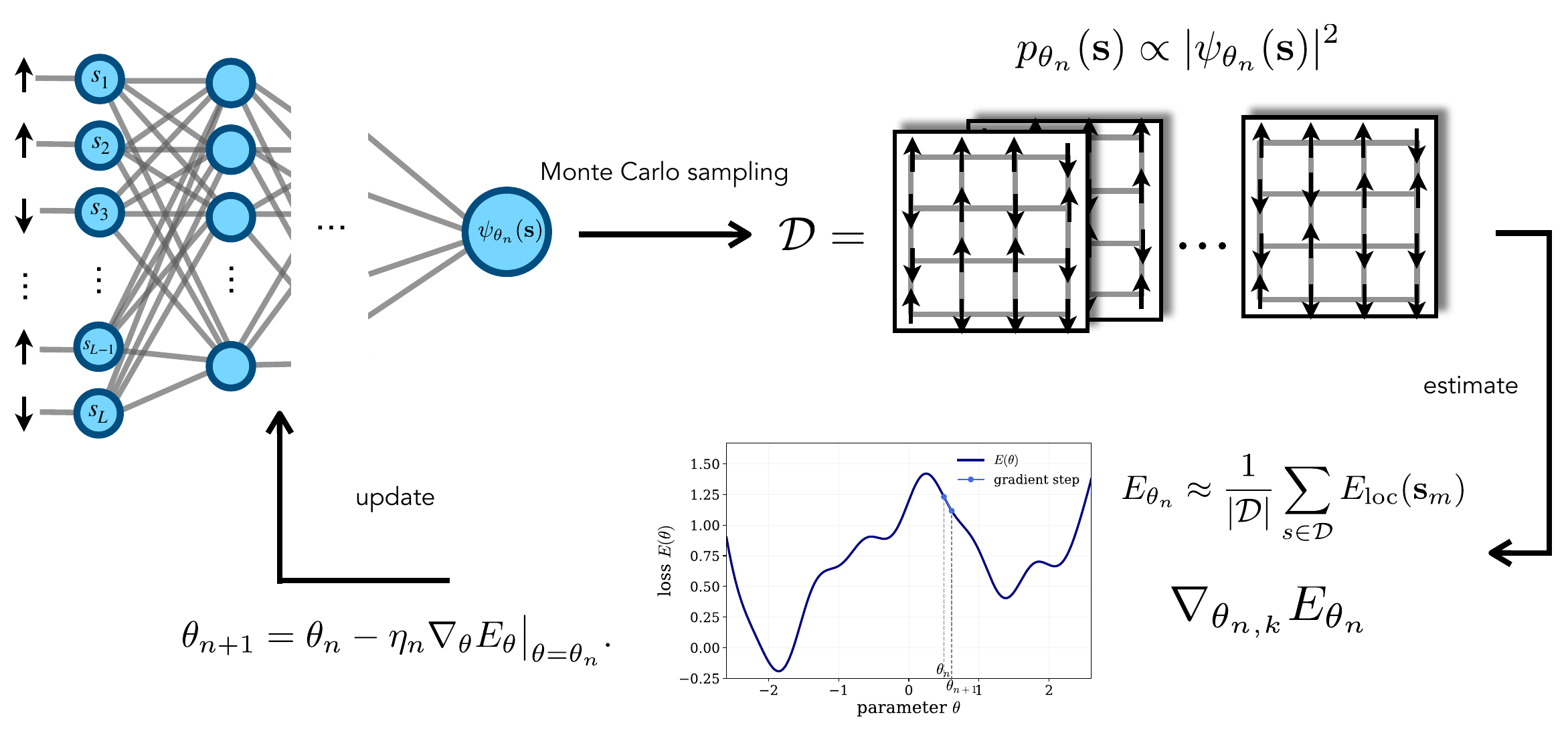}
 \caption{Updating the neural network parameters according to the approximative gradient of the energy obtained via Monte Carlo sampling.}
 \label{Fig:vmc}
\end{figure}
The expectation value of a general quantum-mechanical observable $\hat O$ with respect
to the trial wavefunction $|\psi_{\theta}\rangle$ is
\begin{equation}
    \label{eq:exp_O}
    \langle \hat O \rangle_{\theta}
    =
    \frac{
        \langle \psi_{\theta}|\hat O|\psi_{\theta}\rangle
    }{
        \langle \psi_{\theta}|\psi_{\theta}\rangle
    } .
\end{equation}
By inserting a resolution of the identity,
\begin{equation}
    \sum_{\mathbf{s}}
    |\mathbf{s}\rangle\langle \mathbf{s}|
    =
    \mathbb{I},
\end{equation}
and using the Born-rule probability distribution
\begin{equation}
    p_{\theta}(\mathbf{s})
    =
    \frac{
        |\psi_{\theta}(\mathbf{s})|^2
    }{
        \sum_{\mathbf{s}'}
        |\psi_{\theta}(\mathbf{s}')|^2
    },
\end{equation}
we can rewrite the expectation value as an average over classical configurations:
\begin{equation}
    \label{eq:av_local}
    \langle \hat O \rangle_{\theta}
    =
    \sum_{\mathbf{s}}
    p_{\theta}(\mathbf{s})
    O_{\mathrm{loc}}(\mathbf{s})
    =
    \mathbb{E}_{p_{\theta}}
    \left[
        O_{\mathrm{loc}}(\mathbf{s})
    \right].
\end{equation}
Here we have defined the local observable
\begin{equation}
    O_{\mathrm{loc}}(\mathbf{s})
    =
    \sum_{\mathbf{s}'}
    \langle \mathbf{s}|\hat O|\mathbf{s}'\rangle
    \frac{
        \psi_{\theta}(\mathbf{s}')
    }{
        \psi_{\theta}(\mathbf{s})
    } .
\end{equation}

This formulation allows us to estimate the quantum expectation value using a classical Monte Carlo average. 
We first generate $M$ samples $\{\mathbf{s}^{(1)},\dots,\mathbf{s}^{(M)}\}$ from $p_\theta(\mathbf{s})$, for example using Markov-chain Monte Carlo. Starting from a configuration $\mathbf{s}$, one proposes a local or nonlocal update $\mathbf{s}\to\mathbf{s}'$ and accepts it with probability
\begin{equation}
    A(\mathbf{s}\to\mathbf{s}')
    =
    \min\left[
        1,
        \frac{|\psi_\theta(\mathbf{s}')|^2}{|\psi_\theta(\mathbf{s})|^2}
        \frac{T(\mathbf{s}'\to\mathbf{s})}{T(\mathbf{s}\to\mathbf{s}')}
    \right].
\end{equation}
Here $T(\mathbf{s}\to\mathbf{s}')$ is the probability of proposing configuration $s'$ when the current configuration is $s$. It is determined by the chosen Monte Carlo update scheme, for example by selecting a random spin to flip or a pair of spins to exchange. For symmetric update schemes, $T(\mathbf{s}\to\mathbf{s}') = T(\mathbf{s}'\to\mathbf{s})$, the proposal probabilities cancel in the acceptance ratio.
After sufficiently many such Monte Carlo proposals and updates, the samples follow the distribution $p_\theta(\mathbf{s})$ as desired.
In contrast, autoregressive neural quantum states factorize the probability distribution as
\begin{equation}
    p_\theta(\mathbf{s})
    =
    \prod_{i=1}^N
    p_\theta(s_i|s_1,\dots,s_{i-1}),
\end{equation}
such that configurations can be sampled directly from the normalized conditional probabilities, without a Markov-chain, see Sec.~\ref{sec:Autoregressive}. This avoids autocorrelation between samples, but imposes an ordering of the degrees of freedom and requires an architecture compatible with the autoregressive factorization. This is often achieved through an explicit masking.

Upon sampling $M$ samples from the distribution $p_\theta(\mathbf{s})$, we compute the sample mean of the local observable:
\begin{equation}
    \langle \hat O \rangle_{\theta}
    \approx
    \frac{1}{M}
    \sum_{m=1}^{M}
    O_{\mathrm{loc}}(\mathbf{s}_m).
\end{equation}

\paragraph{Sampling uncertainty.--}
Metropolis--Hastings sampling requires an ergodic update scheme within the allowed support, together with equilibration. The correct stationary distribution alone does not ensure rapid mixing, and successive samples are generally correlated. For a stationary Markov chain, let $f_m=f(\mathbf{s}_m)$ be a real-valued measured observable.
Its normalized autocorrelation at lag $t$ is
\begin{equation}
  \rho_f(t)
  =\frac{\langle(f_m-\langle f\rangle)
                   (f_{m+t}-\langle f\rangle)\rangle}
         {\langle(f_m-\langle f\rangle)^2\rangle}.
\end{equation}
It measures how strongly measurements separated by $t$ sampling steps remain correlated. The integrated autocorrelation time and effective sample size are
\begin{equation}
  \tau_{\mathrm{int}}
  =\frac12+\sum_{t=1}^{\infty}\rho_f(t),
  \qquad
  M_{\mathrm{eff}}\simeq\frac{M}{2\tau_{\mathrm{int}}}.
\end{equation}
The standard error is approximately
\begin{equation}
  \operatorname{SE}(\bar f)
  \simeq\sqrt{\frac{\operatorname{Var}(f)}{M_{\mathrm{eff}}}},
\end{equation}
rather than the independent-sample expression with \(M\). Autocorrelation times depend on the observable and update scheme; binning and independent chains provide useful checks. For the real energy, one may apply this analysis to \(\operatorname{Re}E_{\mathrm{loc}}\).


In order to find the ground state, we need to evaluate the expectation value of the Hamiltonian $\hat H$, which defines the variational energy, $
    E_{\theta}
    =
    \langle \hat H\rangle_{\theta}$.
The corresponding local observable is the local energy,
\begin{equation}
    E_{\mathrm{loc}}(\mathbf{s})
    =
    \sum_{\mathbf{s}'}
    H_{\mathbf{s},\mathbf{s}'}
    \frac{
        \psi_{\theta}(\mathbf{s}')
    }{
        \psi_{\theta}(\mathbf{s})
    },
\end{equation}
where
\begin{equation}
    H_{\mathbf{s},\mathbf{s}'}
    =
    \langle \mathbf{s}|\hat H|\mathbf{s}'\rangle .
\end{equation}
The variational energy can therefore be estimated as
\begin{equation}
    E_{\theta}
    =
    \mathbb{E}_{p_{\theta}}
    \left[
        E_{\mathrm{loc}}(\mathbf{s})
    \right]
    \approx
    \frac{1}{M}
    \sum_{m=1}^{M}
    E_{\mathrm{loc}}(\mathbf{s}_m),
    \qquad
    \mathbf{s}_m\sim p_{\theta}(\mathbf{s}).
\end{equation}
To evaluate the local energy for a given sample $\mathbf{s}$, one only needs the configurations $\mathbf{s}'$ connected to $\mathbf{s}$ by nonzero Hamiltonian matrix elements $H_{\mathbf{s},\mathbf{s}'}$, together with the corresponding wavefunction ratios
\begin{equation}
    \frac{\psi_{\theta}(\mathbf{s}')}{\psi_{\theta}(\mathbf{s})}.
\end{equation}

\paragraph{Example: transverse-field Ising model.--}
Consider
\begin{equation}
  \hat H=-J\sum_{\langle i,j\rangle}\sigma_i^z\sigma_j^z
         -h\sum_i\sigma_i^x,
\end{equation}
where \(s_i=\pm1\) are the eigenvalues of \(\sigma_i^z\).
The interaction is diagonal in this basis, while \(\sigma_i^x\) flips spin \(i\). Writing \(s^{(i)}\) for the configuration with only that spin flipped gives
\begin{equation}
  E_{\mathrm{loc}}(s)
  =-J\sum_{\langle i,j\rangle}s_i s_j
   -h\sum_i\frac{\psi_\theta(s^{(i)})}{\psi_\theta(s)}.
\end{equation}
Thus, for each sampled configuration, one evaluates the diagonal term and the amplitude ratios of the \(N\) connected configurations. The computational cost includes these connected-state evaluations, not only one network forward pass. If the network outputs a log-amplitude, ratios can be formed a 
\(\exp[\log\psi_\theta(\mathbf{s}^{(i)})-\log\psi_\theta(\mathbf{s})]\).

\subsubsection{Simple ground state search}

For a ground state search, we want to minimize the energy, i.e. our cost function is $E_{\theta}$. 
In order to optimize the network parameters $\boldsymbol{\theta}$, we must compute the energy gradient with respect to each variational parameter. For real variational parameters $\theta_k$, the wavefunction may still be complex. Define
\begin{equation}
  \mathcal O_k(\mathbf{s})
  =\partial_{\theta_k}\log\psi_\theta(\mathbf{s}),
  \qquad
  \partial_{\theta_k}\psi_\theta(\mathbf{s})
  =\psi_\theta(\mathbf{s})\mathcal O_k(\mathbf{s}).
\end{equation}
This is the logarithmic-derivative trick: a wavefunction derivative becomes a multiplicative quantity that can be averaged over samples.

Writing $Z_\theta=\langle\psi_\theta|\psi_\theta\rangle$ and using the Hermiticity of $\hat H$ gives
\begin{align}
  \partial_{\theta_k}E_\theta
  &=
  \frac{2\operatorname{Re}
  \langle\partial_{\theta_k}\psi_\theta|\hat H|\psi_\theta\rangle}
       {Z_\theta}
  -E_\theta\frac{\partial_{\theta_k}Z_\theta}{Z_\theta},
  \\
  \frac{\partial_{\theta_k}Z_\theta}{Z_\theta}
  &=2\operatorname{Re}\langle\mathcal O_k\rangle,
  \qquad
  \frac{\langle\partial_{\theta_k}\psi_\theta|
                  \hat H|\psi_\theta\rangle}{Z_\theta}
  =\langle\mathcal O_k^*E_{\mathrm{loc}}\rangle.
\end{align}
Consequently,
\begin{equation}
  \partial_{\theta_k}E_\theta
  =2\operatorname{Re}\left[
    \langle\mathcal O_k^*E_{\mathrm{loc}}\rangle
    -\langle\mathcal O_k^*\rangle
     \langle E_{\mathrm{loc}}\rangle
  \right],
\end{equation}
where averages are taken with respect to $p_\theta$.
The subtraction originates from differentiating the normalization. For a neural network, $\mathcal O_k$ is computed by automatic differentiation.

Crucially, the gradient can be estimated from the same set of $M$ samples used to compute the energy:
\begin{equation}
\nabla_{\theta_k} E_{\theta} \approx 2 \text{Re} \left( \frac{1}{M}\sum_{i=1}^M E_{\text{loc}}(\mathbf{s}_i) \mathcal{O}_k^*(\mathbf{s}_i) - \left(\frac{1}{M}\sum_{i=1}^M E_{\text{loc}}(\mathbf{s}_i)\right) \left(\frac{1}{M}\sum_{i=1}^M \mathcal{O}_k^*(\mathbf{s}_i)\right) \right)
\end{equation}
With the ability to compute this stochastic gradient, we can employ standard gradient-based optimization algorithms, such as Stochastic Gradient Descent (SGD) or Adam, to iteratively update the network parameters and minimize the energy:
\begin{equation}
\theta \leftarrow \theta - \eta \nabla_{\theta} E_{\theta}
\end{equation}
where $\eta$ is the learning rate. This iterative process of sampling, calculating the energy and its gradient, and updating the parameters constitutes the complete VMC optimization loop.

\paragraph{Checking convergence.--}
The exact variational expectation satisfies \(E_\theta\geq E_0\), but a finite-sample estimate can fluctuate below \(E_0\). Individual local energies are not variational bounds either: $\operatorname{Re}E_{\mathrm{loc}}(\mathbf{s})$ can lie below $E_0$, even though their exact average cannot. Statistical error bars quantify sampling uncertainty, not the error of the variational ansatz. A stable training curve alone does not establish convergence to the ground state.
Useful checks include small-system comparisons with exact diagonalization, repeated runs from different initializations, and stability under changes of sample count and ansatz size. Final energies and observables should be estimated using fresh samples with the optimized parameters held fixed.

\paragraph{Energy and state accuracy.--}
If the ground state is nondegenerate and the spectral gap is \(\Delta=E_1-E_0>0\), a normalized trial state obeys 
\begin{equation}
  1-|\langle0|\bar\psi_\theta\rangle|^2
  \leq\frac{E_\theta-E_0}{\Delta}.
\end{equation}
Consequently, a small energy error guarantees high fidelity only relative to the relevant gap. This becomes particularly restrictive near degeneracies or in large gapless systems.
For a degenerate ground space, the same argument bounds the weight outside that space using the gap to the first higher energy.
When working in a fixed symmetry sector, the energy and gap in this argument refer to that sector.

The energy variance
\begin{equation}
  \sigma_H^2
  =\langle\hat H^2\rangle_\theta-E_\theta^2
  =\|(\hat H-E_\theta)|\bar\psi_\theta\rangle\|^2
\end{equation}
is another useful diagnostic. It vanishes for an eigenstate, including an excited eigenstate, and therefore does not alone identify the ground state. When the wavefunction has full support in the working basis,
\begin{equation}
  \sigma_H^2
  =\mathbb E_{p_\theta}
    [|E_{\mathrm{loc}}-E_\theta|^2].
\end{equation}
With exact zeros, the local-energy estimator misses residual components on configurations outside the wavefunction's support. These vanish if the support is invariant under $\hat H$; related support-mismatch problems in VMC are discussed in Ref.~\cite{Wan2026BlurredSampling}.

\subsection{Stochastic reconfiguration}

Simple gradient descent updates the parameters according to the Euclidean gradient in parameter space. However, the physically relevant distance is not the Euclidean distance between parameter vectors, but the distance between the corresponding quantum states. Stochastic reconfiguration (SR), an established tool in the variational Monte Carlo community, takes this geometry into account. The basic idea of SR is to perform an approximate imaginary-time evolution~\cite{Sorella1998} and thereby ultimately project onto the ground state.

Let $\{|n\rangle\}$ be the eigenstates of the Hamiltonian,
\begin{equation}
    \hat H|n\rangle = E_n|n\rangle,
    \qquad E_0 \leq E_1 \leq E_2 \leq \cdots.
\end{equation}
Starting from an initial state with nonzero overlap with the
ground state,
\begin{equation}
    |\psi(0)\rangle = \sum_n c_n |n\rangle,
    \qquad c_0 \neq 0,
\end{equation}
imaginary-time evolution gives
\begin{equation}
    |\psi(\tau)\rangle =
    e^{-\tau\hat H}|\psi(0)\rangle
    = \sum_n c_n e^{-\tau E_n}|n\rangle.
\end{equation}
After factoring out the ground-state contribution,
\begin{equation}
    |\psi(\tau)\rangle =
    e^{-\tau E_0}
    \left[
        c_0|0\rangle
        + \sum_{n>0} c_n e^{-\tau(E_n-E_0)}|n\rangle
    \right].
\end{equation}
Thus all excited-state contributions are exponentially suppressed
relative to the ground state. After normalization,
\begin{equation}
    \frac{|\psi(\tau)\rangle}{\|\,|\psi(\tau)\rangle\,\|}
    \xrightarrow{\tau\to\infty} |0\rangle,
\end{equation}
up to an overall phase, assuming a nondegenerate ground state.

Stochastic reconfiguration can be understood as projecting this
imaginary-time evolution onto the variational manifold spanned
by the neural quantum state ansatz.

For a small parameter update $\delta\boldsymbol{\theta}$, we
linearize the variational state as
\begin{equation}
    |\psi_{\boldsymbol{\theta}+\delta\boldsymbol{\theta}}\rangle
    \approx
    |\psi_{\boldsymbol{\theta}}\rangle
    + \sum_k \delta\theta_k
    \partial_{\theta_k}|\psi_{\boldsymbol{\theta}}\rangle.
\end{equation}
Imaginary-time evolution, on the other hand, changes the state
in linear approximation as
\begin{equation}
    |\psi_{\boldsymbol{\theta}}\rangle
    \longrightarrow
    (1-\delta\tau\hat H)|\psi_{\boldsymbol{\theta}}\rangle.
\end{equation}

Stochastic reconfiguration chooses $\delta\boldsymbol{\theta}$ such that the variational change of the wavefunction best approximates this imaginary-time step. To see how this leads to the SR equations, we consider the normalized state
$|\bar\psi_\theta\rangle
=|\psi_\theta\rangle/\sqrt{\langle\psi_\theta|\psi_\theta\rangle}$
and its tangent vectors. Since changes of the overall normalization and phase do not change the physical quantum state, we project the parameter derivatives orthogonally to the state itself, thereby retaining only physically meaningful variations of the wavefunction. The corresponding tangent vectors are
\begin{equation}
    |D_k\rangle =
    \left(1-|\bar\psi_\theta\rangle
    \langle\bar\psi_\theta|\right)
    \partial_{\theta_k}|\bar\psi_\theta\rangle.
\end{equation}
Using
$\partial_{\theta_k}\psi_\theta(\mathbf{s})
=\mathcal O_k(\mathbf{s})\psi_\theta(\mathbf{s})$,
differentiation of the normalized state gives, for real parameters,
\begin{equation}
  \partial_{\theta_k}|\bar\psi_\theta\rangle
  =
  \sum_{\mathbf{s}}
  \left[\mathcal O_k(\mathbf{s})
        -\operatorname{Re}\langle\mathcal O_k\rangle\right]
  \bar\psi_\theta(\mathbf{s})|\mathbf{s}\rangle.
\end{equation}
Its component along the state is
\begin{equation}
  \langle\bar\psi_\theta|
  \partial_{\theta_k}\bar\psi_\theta\rangle
  =
  \langle\mathcal O_k\rangle
  -\operatorname{Re}\langle\mathcal O_k\rangle.
\end{equation}
This purely imaginary component describes an infinitesimal overall phase. Removing it by the orthogonal projection yields
\begin{equation}
  |D_k\rangle
  =
  \sum_{\mathbf{s}}
  \left[\mathcal O_k(\mathbf{s})
        -\langle\mathcal O_k\rangle\right]
  \bar\psi_\theta(\mathbf{s})|\mathbf{s}\rangle.
\end{equation}

The imaginary-time Schr\"odinger equation for a normalized state reads
\begin{equation}
    \frac{\partial}{\partial\tau}
    |\bar\psi_\theta\rangle
    =-(\hat H-E_\theta)|\bar\psi_\theta\rangle.
\end{equation}
Define the target imaginary-time change
\begin{equation}
  |v\rangle
  =-\delta\tau(\hat H-E_\theta)|\bar\psi_\theta\rangle.
\end{equation}
The variational change is $\sum_l\delta\theta_l|D_l\rangle$.
For real parameter updates, we minimize
\begin{align}
  \mathcal C(\delta\boldsymbol{\theta})
  &=
  \left\|\sum_l\delta\theta_l|D_l\rangle-|v\rangle\right\|^2
  \\
  &=
  \sum_{kl}\delta\theta_k\delta\theta_l
      \operatorname{Re}\langle D_k|D_l\rangle
  -2\sum_k\delta\theta_k
      \operatorname{Re}\langle D_k|v\rangle
  +\langle v|v\rangle.
\end{align}
The last term is independent of the update. Setting the derivative with respect to $\delta\theta_k$ to zero gives
\begin{equation}
  \sum_l\operatorname{Re}\langle D_k|D_l\rangle
       \delta\theta_l
  =
  \operatorname{Re}\langle D_k|v\rangle
  =
  -\delta\tau\operatorname{Re}
       \langle D_k|\hat H|\bar\psi_\theta\rangle,
\end{equation}
where $\langle D_k|\bar\psi_\theta\rangle=0$ removes the term proportional to $E_\theta$. Thus, the SR matrix is the overlap (Gram) matrix of tangent vectors, while the right-hand side describes the projection of the imaginary-time evolution onto the variational tangent space.

This leads to the SR equations
\begin{equation}
    \boxed{
    \sum_l \operatorname{Re}S_{kl}\,\delta\theta_l
    =-\delta\tau\,\operatorname{Re}F_k,
    }
    \label{eq:SR}
\end{equation}
where
\begin{equation}
    S_{kl}
    = \langle \mathcal{O}_k^* \mathcal{O}_l \rangle_c
    = \langle \mathcal{O}_k^* \mathcal{O}_l \rangle
    - \langle \mathcal{O}_k^* \rangle
      \langle \mathcal{O}_l \rangle
\end{equation}
is the quantum geometric tensor, and
\begin{equation}
    F_k
    = \langle \mathcal{O}_k^* E_{\mathrm{loc}} \rangle_c
    = \langle \mathcal{O}_k^* E_{\mathrm{loc}} \rangle
    - \langle \mathcal{O}_k^* \rangle
      \langle E_{\mathrm{loc}} \rangle.
\end{equation}
Here the expectation values are evaluated with respect to
$p_\theta(s)$, as before. The update therefore reads
\begin{equation}
    \boxed{
    \delta\boldsymbol{\theta}
    =-\delta\tau\,
    (\operatorname{Re}S)^{-1}
    \operatorname{Re}\boldsymbol{F}.
    }
\end{equation}

\paragraph{Natural gradient interpretation.--}
Ordinary gradient descent updates the parameters in the direction of the negative energy gradient, $\delta\boldsymbol{\theta}
=-\eta\nabla_\theta E_\theta$. However, it implicitly measures the size of parameter changes using the Euclidean distance
$\sum_k(\delta\theta_k)^2$. This is generally not the physically relevant distance: a small change of one parameter may strongly change the wavefunction, whereas a much larger change of another parameter may hardly affect it.

A natural measure of the difference between two normalized quantum states is their infidelity,
$1-|\langle\bar\psi_\theta|
\bar\psi_{\theta+d\theta}\rangle|^2$.
For infinitesimal parameter changes, expanding the infidelity to second order gives
\begin{equation}
ds^2
=
\sum_{kl}\operatorname{Re}S_{kl}\,
d\theta_kd\theta_l,
\end{equation}
which defines the Fubini--Study metric on the variational manifold.
Thus, $\operatorname{Re}S$ defines the metric on the variational manifold. A \emph{natural gradient} is a gradient that takes this metric into account rather than using the Euclidean metric of parameter space.

As a simple example to gain intuition, consider a single spin-$1/2$
parametrized by its Bloch-sphere angles,
\begin{equation}
|\psi(\theta,\phi)\rangle
=\cos\frac{\theta}{2}|\uparrow\rangle
+e^{i\phi}\sin\frac{\theta}{2}|\downarrow\rangle.
\end{equation}
Its Fubini--Study metric is
\begin{equation}
ds^2=\frac14\left(d\theta^2+
\sin^2\theta\,d\phi^2\right).
\end{equation}
Thus, changing the azimuthal angle $\phi$ does not change the state at the north pole ($\theta=0$), while the same parameter change produces a finite change of the state at the equator ($\theta=\pi/2$).

\begin{figure}[ht]
\centering
\begin{tikzpicture}[scale=1.1,>=Latex]
  \shade[ball color=nqslight!75,opacity=0.30]
      (0,0) circle (1.35);
  \draw[nqsgray,line width=0.9pt]
      (0,0) circle (1.35);
  \draw[nqsgray,dashed]
      (-1.35,0) arc[start angle=180,
                    end angle=360,
                    x radius=1.35,y radius=0.38];
  \draw[nqsgray]
      (1.35,0) arc[start angle=0,
                   end angle=180,
                   x radius=1.35,y radius=0.38];

  \draw[nqsarr] (0,-1.6)--(0,1.75)
      node[above] {$z$};
  \node[above right] at (0,1.35)
      {$|\uparrow\rangle$};

  \fill[nqsblue] (1.35,0) circle (2.2pt);
  \fill[nqsblue] (1.17,0.19) circle (2.2pt);
  \draw[nqsblue,line width=1.5pt,
        -{Latex[length=2mm]}]
      (1.35,0)
      .. controls (1.34,0.12) ..
      (1.17,0.19);
  \node[right,font=\footnotesize]
      at (1.5,0.23) {finite change};

  \fill[nqsblue] (0.23,1.32) circle (2.2pt);
  \fill[nqsblue] (0.15,1.34) circle (2.2pt);
  \draw[nqsblue,line width=1.5pt,
        -{Latex[length=1.6mm]}]
      (0.23,1.32)--(0.15,1.34);
  \node[right,font=\footnotesize]
      at (0.4,1.10) {small change};

\end{tikzpicture}
\caption{The same change in the azimuthal angle
$\phi$ produces a smaller change of the physical
state near the pole of the Bloch sphere than
at the equator.}
\label{fig:bloch_sr}
\end{figure}
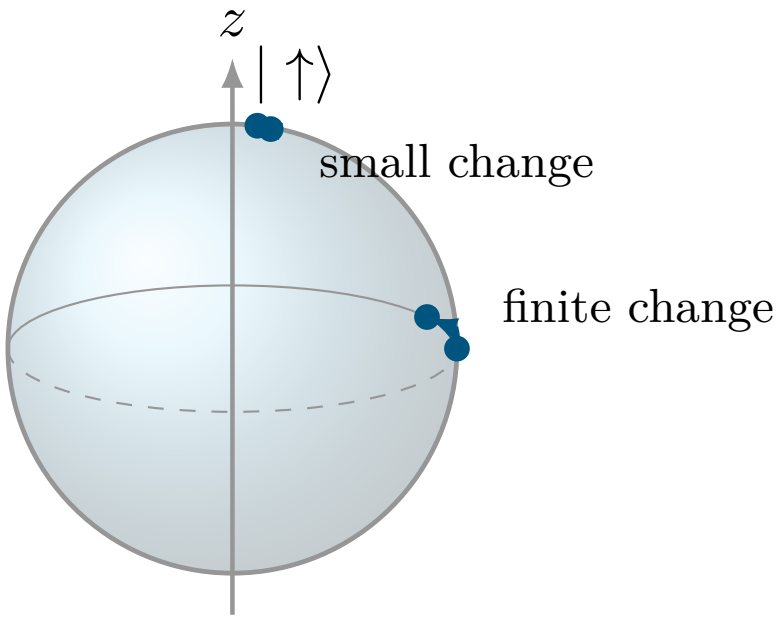

Since the energy gradient is
\begin{equation}
    \frac{\partial E_\theta}{\partial\theta_k}
    =2\operatorname{Re}F_k,
\end{equation}
the SR update is proportional to
\begin{equation}
    \delta\boldsymbol{\theta}
    \propto
    -(\operatorname{Re}S)^{-1}
    \nabla_\theta E_\theta.
\end{equation}
SR therefore rescales the energy gradient according to how strongly different parameter variations change the physical quantum state. This makes the update less sensitive to the particular parametrization of the wavefunction.

\paragraph{Complex variational parameters.--}
The equations above assume real variational parameters, although the wavefunction itself may be complex. For complex parameters $\theta_k\in\mathbb{C}$, a particularly simple case arises when the unnormalized wavefunction is \emph{holomorphic}, i.e.\ it depends analytically on $\theta_k$ without independent dependence on their complex conjugates:
\begin{equation}
    \frac{\partial\psi_\theta(s)}
    {\partial\theta_k^*}=0.
\end{equation}
For example, complex RBM wavefunctions built from exponentials and hyperbolic cosines are holomorphic wherever these functions are regular. Writing $\theta_k=x_k+iy_k$, holomorphicity implies $\partial_{y_k}\psi_\theta=i\,\partial_{x_k}\psi_\theta$.
Thus, variations of the real and imaginary parts of a parameter generate tangent vectors related by multiplication by $i$, allowing the SR equations to be formulated directly in terms of complex parameter updates. In this case, the tangent space is complex linear,
and the SR equations can be written without taking real parts,
\begin{equation}
    \sum_l S_{kl}\,\delta\theta_l
    =-\delta\tau F_k,
    \qquad
    \delta\boldsymbol{\theta}
    =-\delta\tau S^{-1}\boldsymbol{F}.
\end{equation}
For a general nonholomorphic parametrization, one can instead treat the real and imaginary parts of the parameters as independent real variational parameters.

\paragraph{Regularization.--}
In practice, the quantum geometric tensor $S$ may be singular or ill-conditioned. This can happen when different parameter variations produce the same change of the quantum state, or when a parameter direction changes only the overall normalization or phase. The corresponding tangent vectors are linearly dependent or vanish, leading to zero eigenvalues of $S$. Moreover, since $S$ is estimated from a finite number of Monte Carlo samples, its small eigenvalues are particularly sensitive to statistical noise.

Formally, if $S$ has an eigenvalue decomposition $S=U\operatorname{diag}(\lambda_i)U^\dagger$, its inverse contains factors $1/\lambda_i$. Very small eigenvalues can therefore lead to unphysically large and noisy parameter updates. One consequently replaces the inverse by a regularized inverse, for example
\begin{equation}
    S^{-1}\longrightarrow(S+\lambda I)^{-1},
\end{equation}
with $\lambda>0$, or by a pseudoinverse in which directions with very small eigenvalues are discarded. For real parameters, the same procedure is applied to $\operatorname{Re}S$.
These regularization schemes suppress unstable directions while retaining the geometric information contained in the well-resolved eigenmodes.

\paragraph{Real-time evolution.--}
The same tangent-space projection can also be used to approximate real-time dynamics through the time-dependent variational principle (TDVP). For holomorphic complex parametrizations, the equations of motion read
\begin{equation}
    i\sum_l S_{kl}\dot\theta_l=F_k.
\end{equation}
For real variational parameters, the equations depend on the chosen variational principle; in particular, the action-based TDVP involves the imaginary part of the quantum geometric tensor rather than the metric $\operatorname{Re}S$ governing imaginary-time SR.
Real-time dynamics therefore cannot generally be obtained simply by inserting a factor of $i$ into the real-parameter SR equation.

Historically, SR was developed in the variational Monte Carlo community before the use of neural quantum states, where typically only a few variational parameters are used \cite{Sorella1998}. Neural networks on the other hand often operate with orders of magnitude more variational parameters, such that the inversion of the $S$ matrix can become computationally prohibitive. This has motivated approximate or iterative variants of SR, including minimum-step stochastic reconfiguration (minSR) \cite{Chen2024} and related linear-algebra reformulations of SR \cite{Rende2024}, which aim to
retain the geometric advantages of SR while scaling to modern deep NQS architectures.

Building on these scalable formulations of stochastic reconfiguration, several recent works have adapted ideas from modern optimization to the SR update. The SPRING optimizer (Subsampled Projected-Increment Natural Gradient Descent) combines the minimum-step formulation of SR with randomized Kaczmarz-type updates, using subsampled projected increments to accelerate the solution of the SR linear system \cite{Goldshlager2024SPRING}.
A related direction is the MARCH optimizer (Moment-Adaptive ReConfiguration Heuristic), which further incorporates first- and second-moment information, in analogy with the way Adam extends momentum-based gradient descent. In practice, MARCH can be viewed as an adaptive-momentum variant of SR/MinSR designed to improve stability and convergence in large-scale NQS optimizations \cite{Gu2025MARCH}.
These scalable formulations address the cost of solving the SR equations, but they do not remove the need for regularization: in practice, small singular values or noisy directions are still damped or truncated to stabilize the update.

\subsection{Minimum-step stochastic reconfiguration}\label{sec:minsr}

For many neural networks, the number of variational parameters \(P\) is much larger than the number of Monte Carlo samples \(M\). In this regime, explicitly forming and factorizing a \(P\times P\) SR matrix is computationally expensive. The sample-space formulations developed by Chen and Heyl~\cite{Chen2024} and Rende et al.~\cite{Rende2024} make stochastic reconfiguration practical when the number of parameters greatly exceeds the number of samples. Here we introduce the minimum-step formulation of Ref.~\cite{Chen2024}.

For holomorphic complex parameters, the sampled covariance \(S=X^\dagger X\) has complex rank at most \(M-1\). For real parameters and a complex wavefunction, the SR matrix is instead \(\operatorname{Re}S\), whose real rank can reach \(2(M-1)\). The distinction reflects the independent real constraints supplied by the real and imaginary parts of the sampled derivatives.

Given \(M\) Monte Carlo samples \(\{s_i\}_{i=1}^M\), we define the centered logarithmic derivatives
\begin{equation}
    X_{ik}
    =
    \frac{1}{\sqrt{M}}
    \left[
        \mathcal{O}_k(s_i)
        -
        \frac{1}{M}
        \sum_{j=1}^M \mathcal{O}_k(s_j)
    \right],
\end{equation}
where $i=1,\ldots,M$ labels the samples and $k=1,\ldots,P$ labels the variational parameters. The Monte Carlo estimate of the SR matrix is then
\begin{equation}
    S_{kl}
    =
    \langle \mathcal{O}_k^*\mathcal{O}_l\rangle_c
    \simeq
    \frac{1}{M}\sum_{i=1}^M
    \left(
        \mathcal{O}_k(s_i)
        -
        \overline{\mathcal{O}_k}
    \right)^*
    \left(
        \mathcal{O}_l(s_i)
        -
        \overline{\mathcal{O}_l}
    \right)
    =
    (X^\dagger X)_{kl},
\end{equation}
with $\overline{\mathcal{O}_k}=M^{-1}\sum_i\mathcal{O}_k(s_i)$.
Similarly, we define the vector of centered local energies,
\begin{equation}
    y_i =
    -\frac{\delta\tau}{\sqrt{M}}
    \left[
        E_{\mathrm{loc}}(s_i)
        -\frac{1}{M}\sum_{j=1}^M
        E_{\mathrm{loc}}(s_j)
    \right].
\end{equation}
Then $S\simeq X^\dagger X$ and $-\delta\tau F\simeq X^\dagger y$.
For holomorphic complex parameters, the SR equations therefore become the normal equations for the least-squares problem
\begin{equation}\label{eq:ls}
    \min_{\delta\boldsymbol{\theta}\in\mathbb{C}^P}
    \|X\delta\boldsymbol{\theta}-y\|_2^2.
\end{equation}
For real variational parameters, the same least-squares problem is minimized over $\delta\boldsymbol{\theta}\in\mathbb{R}^P$,
yielding $\operatorname{Re}(X^\dagger X)\delta\boldsymbol{\theta} =\operatorname{Re}(X^\dagger y)$.

For holomorphic complex parameters, the centered problem is underdetermined when $P>M-1$. For real parameters and complex derivatives, underdetermination is guaranteed when $P>2(M-1)$, although dependencies among the derivatives can reduce the rank further. Minimum-step stochastic reconfiguration (minSR)~\cite{Chen2024} selects the solution with the smallest Euclidean parameter displacement among the least-squares minimizers. In the complex case,
\begin{equation}
 \delta\theta_{\rm minSR}=X^+y=X^\dagger(XX^\dagger)^+y,
\end{equation}
where $^+$ denotes the Moore--Penrose pseudoinverse. In a regularized implementation, a common sample-space formula is
\begin{equation}\label{eq:minsr}
 \boxed{\quad\delta\theta=X^\dagger(XX^\dagger+\lambda I_M)^{-1}y\quad}
\end{equation}
with $\lambda>0$. Instead of inverting a $P\times P$ matrix, we solve a system of size $M\times M$. The matrix identity $X^\dagger(XX^\dagger+\lambda I)^{-1}=(X^\dagger X+\lambda I)^{-1}X^\dagger$ connects this to damped SR. The sample-space formulation is attractive when $M\ll P$; its practical speed and memory use also depend on constructing or applying $X$ and on the linear solver. The minimum-norm criterion depends on parameter coordinates, and the regularization is still essential because stochastic noise can amplify poorly constrained directions. 

The complex sample-space formulas assume holomorphic complex variational parameters. For real parameters and a complex wavefunction, introduce
\begin{equation}
    X_R=
    \begin{pmatrix}
        \operatorname{Re}X\\
        \operatorname{Im}X
    \end{pmatrix},
    \qquad
    y_R=
    \begin{pmatrix}
        \operatorname{Re}y\\
        \operatorname{Im}y
    \end{pmatrix}.
\end{equation}
Then
\(X_R^T X_R=\operatorname{Re}(X^\dagger X)\) and
\(X_R^T y_R=\operatorname{Re}(X^\dagger y)\).
The minimum-norm real update is
\begin{equation}
    \delta\theta=X_R^+y_R
    =X_R^T(X_RX_R^T)^+y_R,
\end{equation}
or, with diagonal regularization,
\begin{equation}
    \delta\theta
    =X_R^T(X_RX_R^T+\lambda I_{2M})^{-1}y_R.
\end{equation}
The stacked matrix has \(2M\) rows before accounting for centering.

\section{Fermionic Neural Quantum States}\label{sec:fermions}

Among the most challenging systems for numerical simulations are interacting fermions in two or three spatial dimensions. 
In order to gain intuition how to construct neural networks that can represent quantum states of interacting fermions, we will start from non-interacting fermions on a lattice, following Ref.~\cite{Becca_Sorella_2017}, described by the Hamiltonian 
\begin{equation}
    \hat H_0
    =
    \sum_{i,j}\sum_{\alpha,\beta}
    h_{i\alpha,j\beta}\,
    \hat c_{i\alpha}^\dagger \hat c_{j\beta},
\end{equation}
where $i,j$ label lattice sites and $\alpha,\beta$ label spin. It is useful to combine site and spin into a single index $I=(i,\alpha)$.

Diagonalizing the single-particle Hamiltonian gives orbitals $\Phi_{I\epsilon}$ and operators
\begin{equation}
    \hat \gamma_\epsilon^\dagger
    =
    \sum_I \Phi_{I\epsilon}\hat c_I^\dagger ,
    \qquad
    \hat H_0
    =
    \sum_\epsilon
    \varepsilon_\epsilon
    \hat\gamma_\epsilon^\dagger \hat\gamma_\epsilon .
\end{equation}
For $N$ fermions, the many-body ground state is obtained by occupying the $N$ lowest single-particle orbitals,
\begin{equation}
    |\psi_0\rangle
    =
    \prod_{\epsilon=1}^{N}
    \hat\gamma_\epsilon^\dagger
    |0\rangle
    =
    \prod_{\epsilon=1}^{N}
    \left(
        \sum_I \Phi_{I\epsilon}\hat c_I^\dagger
    \right)
    |0\rangle .
\end{equation}

Now consider a Fock basis state $\ket{\mathbf{s}}$ with occupied spin-orbitals
$I_1,\dots,I_N$, written in a fixed canonical order,
\begin{equation}
    |\mathbf{s}\rangle
    =
    \hat c_{I_1}^\dagger
    \hat c_{I_2}^\dagger
    \cdots
    \hat c_{I_N}^\dagger
    |0\rangle .
\end{equation}
Its overlap with the free-fermion ground state is
\begin{align}
    \langle \mathbf{s}|\psi_0\rangle
    &=
    \langle 0|
    \hat c_{I_N}\cdots \hat c_{I_1}
    \prod_{\epsilon=1}^{N}
    \left(
        \sum_I \Phi_{I\epsilon}\hat c_I^\dagger
    \right)
    |0\rangle .
\end{align}
Only those terms survive in which the $N$ occupied orbitals
$\epsilon=1,\dots,N$ are assigned to the occupied spin-orbitals
$I_1,\dots,I_N$. Thus,
\begin{align}
    \langle \mathbf{s}|\psi_0\rangle
    &=
    \sum_{p\in S_N}
    \left[
        \prod_{\epsilon=1}^{N}
        \Phi_{I_{p(\epsilon)},\epsilon}
    \right]
    \langle 0|
    \hat c_{I_N}\cdots \hat c_{I_1}
    \hat c_{I_{p(1)}}^\dagger
    \cdots
    \hat c_{I_{p(N)}}^\dagger
    |0\rangle .
\end{align}
Using the fermionic anticommutation relations, the creation operators are reordered into the canonical order,
\begin{equation}
    \hat c_{I_{p(1)}}^\dagger
    \cdots
    \hat c_{I_{p(N)}}^\dagger
    =
    \operatorname{sgn}(p)
    \hat c_{I_1}^\dagger
    \cdots
    \hat c_{I_N}^\dagger .
\end{equation}
Therefore,
\begin{equation}
    \langle 0|
    \hat c_{I_N}\cdots \hat c_{I_1}
    \hat c_{I_{p(1)}}^\dagger
    \cdots
    \hat c_{I_{p(N)}}^\dagger
    |0\rangle
    =
    \operatorname{sgn}(p),
\end{equation}
and hence
\begin{equation}
    \langle \mathbf{s}|\psi_0\rangle
    =
    \sum_{p\in S_N}
    \operatorname{sgn}(p)
    \prod_{\epsilon=1}^{N}
    \Phi_{I_{p(\epsilon)},\epsilon}.
\end{equation}
\index{Determinant}
This is precisely the Leibniz formula for the determinant of the matrix obtained by selecting from $\Phi$ the rows corresponding to the occupied spin-orbitals in $\mathbf{s}$:
\begin{equation}
    \langle \mathbf{s}|\psi_0\rangle
    =
    \det
    \begin{pmatrix}
        \Phi_{I_1,1} & \Phi_{I_1,2} & \cdots & \Phi_{I_1,N}\\
        \Phi_{I_2,1} & \Phi_{I_2,2} & \cdots & \Phi_{I_2,N}\\
        \vdots & \vdots & & \vdots\\
        \Phi_{I_N,1} & \Phi_{I_N,2} & \cdots & \Phi_{I_N,N}
    \end{pmatrix}
     .
\end{equation}
Equivalently, if $\mathbf{s}\circ \Phi$ denotes the submatrix of $\Phi$ obtained by selecting the occupied rows specified by $\mathbf{s}$, then
$    \langle \mathbf{s}|\psi_0\rangle
    =
    \det(\mathbf{s}\circ \Phi)$.
At this point, we have an exact expression for the wavefunction coefficients $\psi_0(\mathbf{s})$ of the ground state of a fermionic system without interactions and without neural network. 

In order to include interactions, we have to go beyond the single-particle orbitals used so far. 
As a concrete example, we consider the prototypical model for interacting spin-$1/2$ fermions on a lattice: the Fermi-Hubbard model, given by 
\begin{equation}
    \hat H
    =
    -t
    \sum_{\langle i,j\rangle,\sigma}
    \left(
        \hat c_{i\sigma}^\dagger \hat c_{j\sigma}
        +
        \mathrm{h.c.}
    \right)
    +
    U
    \sum_i
    \hat n_{i\uparrow}\hat n_{i\downarrow}.
\end{equation}
Here $\hat c_{i\sigma}^\dagger$ and $\hat c_{i\sigma}$ create and annihilate a fermion with spin $\sigma\in\{\uparrow,\downarrow\}$ on lattice site $i$. 
The first term describes hopping between nearest-neighbor sites $\langle i,j\rangle$ with amplitude $t$, while the second term describes an on-site interaction of strength $U$ between opposite spins.

As a minimal example, see also \cite{Lange2026_thesis}, we consider the two-site Fermi--Hubbard model in the $N_v=2$ particle sector with $S^z_v=0$. The exact ground state can be written as
\begin{equation}
    |\psi_0\rangle
    =
    \left[
    \frac{\cos\theta}{\sqrt{2}}
    \left(
        \hat c_{1\uparrow}^\dagger \hat c_{1\downarrow}^\dagger
        +
        \hat c_{2\uparrow}^\dagger \hat c_{2\downarrow}^\dagger
    \right)
    +
    \frac{\sin\theta}{\sqrt{2}}
    \left(
        \hat c_{1\uparrow}^\dagger \hat c_{2\downarrow}^\dagger
        +
        \hat c_{2\uparrow}^\dagger \hat c_{1\downarrow}^\dagger
    \right)
    \right]
    |0\rangle .
\end{equation}
The angle $\theta$ is determined by
\begin{equation}
    \frac{1}{\tan\theta}
    =
    u\left(\sqrt{1+\frac{1}{u^2}}-1\right),
    \qquad
    u=\frac{U}{4t}.
\end{equation}
For $U=0$, one has $\theta=\pi/4$, such that all four configurations have equal weight.
In this case the state is a single Slater determinant, $    \langle \mathbf{s}|\psi_{\mathrm{SD}}\rangle
    =
    \det(\mathbf{s}\circ \Phi)$,
with
\begin{equation}
    \Phi
    =
    \begin{pmatrix}
        \frac{1}{\sqrt{2}} & 0 \\
        \frac{1}{\sqrt{2}} & 0 \\
        0 & \frac{1}{\sqrt{2}} \\
        0 & \frac{1}{\sqrt{2}}
    \end{pmatrix}.
\end{equation}
The rows label the available local spin-orbitals $(1\uparrow,2\uparrow,1\downarrow,2\downarrow)$. The columns contain the amplitudes of the two occupied delocalized bonding orbitals,
$(|1\uparrow\rangle+|2\uparrow\rangle)/\sqrt2$ and $(|1\downarrow\rangle+|2\downarrow\rangle)/\sqrt2$. Selecting the two occupied rows for a configuration $\mathbf{s}$ gives the $2\times2$ matrix whose determinant is its wavefunction amplitude.

For $U>0$, the relative weight of doubly occupied configurations is reduced, while inter-site singlet configurations become enhanced. This can no longer be represented by a single Slater determinant of the visible fermions. In order to express this state, we introduce a single (spinless) hidden fermion, that can occupy two possible hidden states, denoted by $S$ and $D$. 
The hidden orbital is chosen as
$    \widetilde \Phi
    =
   \left(
        c\tan\theta,
        c
    \right)^T$,
where $c$ is a normalization constant.
The hidden occupation $\widetilde{\mathbf{s}}$ is made explicitly dependent on the configuration of the visible fermions,
\begin{equation}
    \widetilde{\mathbf{s}}(\mathbf{s})
    =
    \begin{cases}
        S, & \text{if there is no double occupation in } \mathbf{s},\\
        D, & \text{otherwise}.
    \end{cases}
\end{equation}
Thus the hidden fermion selects different hidden amplitudes depending on whether the visible configuration is singly occupied on both sites or contains a doublon.
In order to obtain the wave function of the physical fermions, we project back onto the physical Hilbert space by fixing the hidden occupation according to $\widetilde{\mathbf{s}}(\mathbf{s})$, expressed as $\hat{P}$ below:
\begin{align}
    |\psi_{\mathrm{HFDS}}\rangle
    =
    \hat P
    \Bigg[
    &
    \frac{c}{2}
    \left(
        \hat c_{1\uparrow}^\dagger \hat c_{1\downarrow}^\dagger
        +
        \hat c_{2\uparrow}^\dagger \hat c_{2\downarrow}^\dagger
    \right)
    |0\rangle_v \otimes |D\rangle_h
    \nonumber\\
    &+
    \frac{c\tan\theta}{2}
    \left(
        \hat c_{1\uparrow}^\dagger \hat c_{2\downarrow}^\dagger
        +
        \hat c_{2\uparrow}^\dagger \hat c_{1\downarrow}^\dagger
    \right)
    |0\rangle_v \otimes |S\rangle_h
    \Bigg].
\end{align}
The hidden fermion thus, similar to the hidden nodes in the RBM examples above, mediates correlations between the physical or visible fermions and allow us to express correlated fermionic states as the determinant of an enlarged matrix. 

The two-site example illustrates the basic idea behind hidden fermion determinant states, originally introduced in Ref.~\cite{Moreno2022}:
one augments the physical Hilbert space by auxiliary fermionic degrees of freedom and then projects back to the physical Hilbert space. The hidden degrees of freedom allow the effective determinant to depend on the visible configuration.

We will now introduce this approach a bit more generally, i.e. going beyond the toy example of two visible and a single hidden fermion. 
We denote a Fock-space configuration in the enlarged Hilbert space by $|\mathbf{s},\widetilde{\mathbf{s}}\rangle$, where $\mathbf{s}$ labels the physical fermion occupations and $\widetilde{\mathbf{s}}$ labels the hidden fermion occupations. 
For $N$ visible and $r$ hidden fermions, choose $N+r$ occupied single-particle orbitals in the enlarged space. Their amplitudes form the matrix
\begin{equation}
  \Phi=
  \begin{pmatrix}\Phi_v\\\Phi_h\end{pmatrix},
  \qquad
  \Phi_v\in\mathbb C^{L_v\times(N+r)},
  \qquad
  \Phi_h\in\mathbb C^{L_h\times(N+r)},
\end{equation}
where $L_v$ and $L_h$ count the available visible and hidden modes. Both row blocks contain all $N+r$ orbital columns:
an orbital can have components in both sectors. Selecting $N$ occupied visible rows and $r$ occupied hidden rows gives a square $(N+r)\times(N+r)$ matrix. Before projection, the amplitude is therefore
\begin{equation}
    \langle \mathbf{s},\widetilde{\mathbf{s}}|\psi_{\mathrm{HFDS}}\rangle
    =
    \det
    \begin{pmatrix}
        \mathbf{s}\circ \Phi_v \\
        \widetilde{\mathbf{s}}\circ \Phi_h
    \end{pmatrix}.
\end{equation}
Here $\mathbf{s}\circ \Phi_v$ denotes the rows of $\Phi_v$ selected by the occupied visible spin-orbitals in $\mathbf{s}$, and $\widetilde{\mathbf{s}}\circ \Phi_h$ denotes the rows of $\Phi_h$ selected by the occupied hidden modes.
To obtain a wavefunction in the physical Hilbert space, the hidden configuration is made dependent on the visible one, $\widetilde{\mathbf{s}}
    =
    \widetilde{\mathbf{s}}(\mathbf{s})$.
This gives the projected amplitude
\begin{equation}
    \langle \mathbf{s}|\psi_{\mathrm{HFDS}}\rangle
    =
    \det
    \begin{pmatrix}
        \mathbf{s}\circ \Phi_v \\
        \widetilde{\mathbf{s}}(\mathbf{s})\circ \Phi_h
    \end{pmatrix}.
\end{equation}

The lower blocks are configuration-dependent because the hidden occupation $\widetilde{\mathbf{s}}(\mathbf{s})$ is chosen as a function of the visible configuration.
Thus, hidden fermions turn a fixed Slater determinant in an enlarged Hilbert space into a configuration-dependent determinant in the physical Hilbert space,
\begin{equation}
    \psi_{\mathrm{HFDS}}(\mathbf{s})
    =
    \det M(\mathbf{s})
    .
\end{equation}

In a common implementation, the network directly outputs the $r\times(N+r)$ lower block as a function of $\mathbf{s}$, rather than producing a discrete hidden occupation explicitly. For complex entries, real and imaginary parts may be represented by separate outputs. The upper block is obtained by selecting the occupied visible rows from a variational orbital matrix.

A different view on the entire hidden fermion construction is thus that the final non-linear activation function is a determinant \cite{doeschl2025}. 
From a standard machine-learning perspective, a determinant is an unusual choice of non-linear activation. However, as we have seen above, from a physical perspective, this choice comes very naturally, as free fermions are captured exactly, and correlations can be encoded efficiently. An additional angle on why the determinant can be a highly efficient non-linear activation function is that it naturally leads to high-order correlations between the different inputs and thus visible nodes, which can e.g. easily lead to a favorable entanglement scaling as discussed in more detail in Sec.~\ref{sec:Entanglement}. 

Evaluating the enlarged determinant costs $\mathcal O((N+r)^3)$ using dense linear algebra, in addition to the network evaluation. Fast determinant-ratio updates are possible when a Monte Carlo move changes the matrix by a low-rank perturbation. A local change of $\mathbf{s}$ does not guarantee this: a neural network may change all entries of the lower block. Efficient updates therefore depend on the architecture \cite{Gu2026}.

Apart from the hidden fermion determinant states, there are other neural quantum state constructions in similar spirit to describe interacting fermions.
 Let $s$ be a Fock-space configuration of $N$ fermions, and let $A(s)$ be the $N\times N$ matrix whose rows correspond to occupied local spin-orbitals and whose columns label the occupied single-particle orbitals in a chosen canonical order. The reference wavefunction is $\psi_0(s)=\det A(s)$.

 \paragraph{Jastrow factors.-- }
A Jastrow ansatz multiplies the reference determinant by a correlator,
\begin{equation}
 \psi_J(s)=e^{J_\theta(s)}\det A(s),\qquad
 J_\theta(s)=\sum_i u_i n_i+\frac12\sum_{i\neq j}v_{ij}n_in_j+\cdots.
\end{equation}
The coefficients may be variational numbers or produced by a neural network \cite{Nomura2017,Humeniuk2023}; $J_\theta$ may be complex if a phase correction is desired. A real Jastrow factor changes the amplitudes but not the relative signs of configurations where the reference determinant is nonzero. Importantly, for any finite $J_\theta(s)$, multiplication does not remove an exact zero of the determinant. A Jastrow factor is therefore natural for density correlations and suppressing energetically costly configurations, but its ability to change the nodal or sign structure is limited compared with backflow.

\paragraph{Neural backflow.--}
In neural backflow~\cite{Luo2019}, the orbital matrix depends on the entire occupation pattern,
\begin{equation}
 \psi_{\rm BF}(s)=\det\left[A(s)+\Delta_\theta(s)\right],
\end{equation}
where the network produces the entries of $\Delta_\theta(s)$ (or an equivalent multiplicative orbital transformation). Because the orbitals themselves change when other particles move, backflow modifies both correlations and the sign or nodal structure of the determinant. This is more flexible than merely multiplying a fixed determinant by a nonzero scalar correlator. A Jastrow--backflow state combines both mechanisms:
\begin{equation}
 \psi_{\rm JBF}(s)=e^{J_\theta(s)}\det\left[A(s)+\Delta_\theta(s)\right].
\end{equation}

\paragraph{Hidden fermions and their relation to backflow.--}
A hidden-fermion determinant state~\cite{Moreno2022} adds $r$ auxiliary fermionic degrees of freedom and then restricts the enlarged determinant according to a configuration-dependent choice of hidden occupations. Its projected amplitude can be written as a block determinant,
\begin{equation}\label{eq:blocks}
 \psi_{\rm HF}(s)=\det\begin{pmatrix}A(s)&B(s)\\C_\theta(s)&D_\theta(s)\end{pmatrix}.
\end{equation}
The upper $N$ rows correspond to occupied visible modes,
and the lower $r$ rows to hidden modes. Splitting the $N+r$ orbital columns into groups of $N$ and $r$ gives $A\in\mathbb C^{N\times N}$,
$B\in\mathbb C^{N\times r}$, $C_\theta\in\mathbb C^{r\times N}$, and
$D_\theta\in\mathbb C^{r\times r}$. Thus $B$ and $C_\theta$ are already implicit in the full orbital matrix introduced above; they need not vanish. The network-produced lower block is $(C_\theta(\mathbf{s})\;D_\theta(\mathbf{s}))$. If $D_\theta$ is invertible, the Schur-complement identity gives 
\begin{equation}\label{eq:schur}
 \boxed{\quad \psi_{\rm HF}(s)=\det D_\theta(s)\,\det\left[A(s)-B(s)D_\theta(s)^{-1}C_\theta(s)\right].\quad}
\end{equation}
This equation immediately provides the desired connection:
\begin{enumerate}[label=(\roman*)]
\item $\det D_\theta(s)$ acts as a configuration-dependent, generally complex, \emph{determinant Jastrow factor};
\item $\Delta_\theta(s)=-B(s)D_\theta(s)^{-1}C_\theta(s)$ acts as a \emph{backflow correction} to the visible orbital matrix;
\item the correction has rank at most $r$, the number of hidden fermions.
\end{enumerate}
Thus hidden-fermion states can be interpreted as a constrained family of neural-backflow wavefunctions with an additional determinant correlator. The formula holds where $D$ is invertible; the original block determinant remains meaningful when $D$ is singular, even though the separate factors on the right are then not defined. The reverse equivalence requires qualifications: an unrestricted backflow network need not have a low-rank correction of this type. Liu and Clark~\cite{Liu2024} showed how the determinant correlator can, under suitable conditions, be absorbed into a modified backflow correction at the price of increasing its rank. 
This also highlights an important practical tradeoff: increasing the number of hidden fermions enlarges the determinant that must be evaluated, whereas more general neural-backflow architectures can increase the flexibility of the orbital corrections without increasing the determinant size.
Hidden fermions therefore provide a natural factorized, rank-bounded correction, but neural backflow can also be parametrized in low-rank form. Neither construction is uniformly preferable: the useful comparison is accuracy at a given computational budget. For the doped Hubbard model, a comparison using vision-transformer parametrizations found similar accuracies for hidden-fermion and Jastrow--backflow states \cite{Sharma2025SymmetrizedDeterminants}.

\subsection{Pfaffian wavefunctions}\label{sec:pfaff}
A single Slater determinant describes an unpaired fermionic reference state. Many physically relevant states, however, are naturally built from \emph{pairs}, for example BCS superconductors and resonating-valence-bond (RVB) wavefunctions. A number-projected pairing state provides a useful alternative starting point for neural-network correlations. Recent neural Pfaffian--Jastrow constructions for continuum Fermi gases demonstrate this idea in practice~\cite{Kim2024FermiGases}.

For an even number $N=2n$ of fermions, consider a pair-creation operator
\begin{equation}
 \hat P^\dagger=\frac12\sum_{I,J} f_{IJ}\,\hat c_I^\dagger\hat c_J^\dagger,
 \qquad f_{IJ}=-f_{JI},
\end{equation}
where $I,J$ denote spin-orbitals. A state with exactly $2n$ particles is
\begin{equation}
 |\Psi_{\mathrm{pair}}\rangle\propto(\hat P^\dagger)^n|0\rangle.
\end{equation}
For a Fock configuration $s$ with occupied spin-orbitals $I_1,\ldots,I_{2n}$ in a fixed canonical order, its amplitude is, up to a configuration-independent factor,
\begin{equation}\label{eq:pf-pair}
 \psi_{\mathrm{pair}}(s)\propto
 \operatorname{Pf}\!\left[f_{I_a I_b}\right]_{a,b=1}^{2n}.
\end{equation}
The Pfaffian sums over all possible pairings of the occupied particles, including the fermionic signs required when rearranging their creation operators. Unlike a single determinant of occupied one-particle orbitals, this construction naturally encodes pairing correlations.

For an antisymmetric $2n\times2n$ matrix $A=-A^T$, the Pfaffian is
\begin{equation}\label{eq:pf-def}
 \operatorname{Pf}(A)=\frac{1}{2^n n!}
 \sum_{\pi\in S_{2n}}\!\operatorname{sgn}(\pi)
 \prod_{j=1}^{n}A_{\pi(2j-1),\,\pi(2j)}.
\end{equation}
It is analogous to a determinant, but the combinatorial expansion groups indices into \emph{pairs} instead of assigning one orbital to each particle. For four particles,
\begin{equation}
 \operatorname{Pf}(A)=A_{12}A_{34}-A_{13}A_{24}+A_{14}A_{23}.
\end{equation}
Two important identities are
\begin{equation}\label{eq:pf-identities}
 \operatorname{Pf}(A)^2=\det A,\qquad
 \operatorname{Pf}\begin{pmatrix}0&B\\-B^T&0\end{pmatrix}
 =(-1)^{n(n-1)/2}\det B,
\end{equation}
where $B$ is any $n\times n$ matrix. A Pfaffian is defined for even-dimensional antisymmetric matrices; for odd particle number one may introduce an unpaired orbital and use an augmented antisymmetric matrix.

As Eq.~\eqref{eq:pf-identities} shows, determinants are contained in Pfaffians. More concretely, consider $n$ spin-up and $n$ spin-down particles and a pairing ansatz in which only opposite-spin pairs have nonzero amplitude. If the occupied orbitals are ordered with all up spins first and all down spins second, the pairing matrix takes the block form
\begin{equation}
 F(s)=\begin{pmatrix}0&\Phi(s)\\-\Phi(s)^T&0\end{pmatrix},
 \qquad \psi_{\mathrm{pair}}(s)\propto\det\Phi(s).
\end{equation}
Here
\begin{equation}
  \Phi_{ab}(\mathbf{s})
  =f(i_a^\uparrow,j_b^\downarrow)
\end{equation}
is a two-particle pairing amplitude evaluated at the occupied
up- and down-spin positions. The overall sign $(-1)^{n(n-1)/2}$ is fixed by the ordering and is physically irrelevant within this particle sector.

Although the amplitude is a determinant, it is generally not a single Slater determinant: its entries describe pairs, rather than fixed one-particle orbitals. A product of spin-up and spin-down Slater determinants is recovered if
\begin{equation}
  f(i,j)=\sum_{\alpha=1}^{n}u_\alpha(i)v_\alpha(j).
\end{equation}
Then $\Phi=UV^T$, with
$U_{a\alpha}=u_\alpha(i_a^\uparrow)$ and
$V_{b\alpha}=v_\alpha(j_b^\downarrow)$, so that
$\det\Phi=\det U\,\det V$.
Crucially, the same one-particle functions must apply to every configuration. More general pair functions with additional independent components generate sums of such Slater products, providing extra variational flexibility. This flexibility follows from the pairing parametrization, not from counting terms in the determinant or Pfaffian expansion. General Pfaffians also allow same-spin pairing.

A Pfaffian ansatz is particularly natural for describing
paired fermionic states, while a Slater determinant
provides a simpler reference when pairing correlations
are not essential. Both can be evaluated with
$\mathcal O(N^3)$ computational cost.

\paragraph{Neural Pfaffian states.--}
Similar in spirit to the above determinant constructions, the pair amplitudes can themselves be made configuration-dependent, $f_{IJ}\mapsto f_{\theta,IJ}(s)$, or multiplied by a Jastrow factor:
\begin{equation}
 \psi_\theta(s)=e^{J_\theta(s)}\operatorname{Pf}F_\theta(s),
 \qquad F_\theta(s)^T=-F_\theta(s).
\end{equation}
Such ansatz families permit the neural model to change the pairing structure with the surrounding particles~\cite{Kim2024FermiGases}. For a continuum wavefunction, the pair function must transform consistently under exchange of particle coordinates; in a lattice Fock basis, the fixed ordering again determines the physical fermionic signs. The practical cost also depends on the network producing the matrix entries; greater pairing flexibility does not by itself imply a worse asymptotic evaluation scaling. Pairing and unpaired orbitals should be selected based on the target phase and particle-number sector.

\paragraph{Beyond the Hubbard model.--}
The Fermi--Hubbard model discussed above is a minimal setting in which the competition between kinetic energy and local interactions is present. The fermionic constructions discussed above, however, are not restricted to this model. They apply more generally to lattice fermion Hamiltonians, including longer-range hopping \cite{LangeBoehler2025} and interactions \cite{Romero2025}, multi-orbital models \cite{Lange2026,Lange2026_EmeryNQS}, disordered systems, and all-to-all interacting fermionic models \cite{GauvinNdiaeye2025,Denis2025}. 

\paragraph{Lattice versus continuum fermions.--}
The determinant- and Pfaffian-based ideas discussed above for lattice fermions also have natural analogues in continuum systems. In this setting, one often works in a first-quantized representation, where a configuration is given by the particle coordinates $\mathbf{R}=(\mathbf{r}_1,\dots,\mathbf{r}_N)$, possibly together with spin labels, and the wavefunction is represented directly as $\psi_\theta(\mathbf{R})$. Fermionic antisymmetry is then imposed at the level of the coordinate-space wavefunction, rather than through anticommuting creation and annihilation operators. A common strategy is to combine neural-network correlation factors or backflow transformations with antisymmetric structures such as Slater determinants or Pfaffians. This is the basic idea behind continuum fermionic neural-network wavefunctions such as FermiNet and PauliNet, as well as more recent Pfaffian--Jastrow--backflow ans\"atze for continuum Fermi gases
\cite{Pfau2020FermiNet,Hermann2020PauliNet,Kim2024FermiGases}. These continuum constructions are conceptually close to the lattice determinant-based NQS discussed above: neural networks make the orbitals, pair functions, or correlation factors configuration-dependent, thereby introducing correlations beyond a fixed mean-field determinant or Pfaffian. Recent work also investigates the expressivity of fermionic neural-network architectures and asks under which conditions antisymmetric wavefunctions can be approximated systematically by neural ans\"atze
\cite{Fu2026FermiSets,Zhang2026}.

\section{Expressivity: Entanglement properties}\label{sec:Entanglement}

In order to quantify the expressivity of a variational state, some measure has to be chosen. A popular choice is the entanglement, as it provides a resource in quantum computing, plays a crucial role in many quantum systems, and is known to be the guiding principle for matrix product states. 
Typically, we consider the bipartite entanglement, i.e. we split our full system into a subsystem A and B, trace out part B, and consider properties of the resulting reduced density matrix $\rho_A$ of part A in order to quantify how entangled A and B are. Upon writing the full state as a Schmidt decomposition
\begin{equation}
    \ket{\psi} = \sum_j \sqrt{\lambda_j} \ket{\psi_j^A} \otimes \ket{\psi_j^B}
\end{equation}
with Schmidt coefficients $\lambda_j$, we can write the reduced density matrix as
\begin{equation}
    \rho_A = \sum_j e^{-\xi_j} \ket{\psi_j^A} \bra{\psi_j^A}
\end{equation}
with entanglement energies $\xi_j = -\log \lambda_j$. The von Neumann entanglement entropy is then
\begin{equation}
    S_A = -\text{Tr} \rho_A \log \rho_A = -\sum_i \lambda_i \log \lambda_i = \sum_i \lambda_i \xi_i.
\end{equation}
Note that the von Neumann entanglement entropy is just one scalar summary of the entire spectrum, and therefore naturally more information is contained in the full entanglement spectrum. Often the 'amount' of entanglement, and in particular the scaling of $S_A$ with the area (boundary) and volume of the region $A$ is considered. Interesting entanglement properties can however go beyond this scaling, e.g. the topological entanglement entropy. 
For neural quantum states on system sizes beyond exact diagonalization, the von Neumann entanglement entropy cannot be evaluated efficiently and one resorts typically to the second R\'enyi entropy, which can be evaluated based on Monte Carlo samples through the SWAP trick \cite{Hastings2010} as 
\begin{equation}
    S_{2,A} = -\log\text{Tr} \rho_A^2 = -\log\sum_i\lambda_i^2 =  -\log \left< \text{SWAP}_A\right>.
\end{equation}
Similar to the von Neumann entanglement entropy, the second R\'enyi entropy is also a scalar summary of the full entanglement spectrum. The latter is however more sensitive to the largest eigenvalues, while the von Neumann entropy weights the tail of the distribution in comparison more. 

Matrix product states are constructed such that the bond dimension $\chi$ directly corresponds to the number of Schmidt coefficients $\lambda_j$ that is taken into account at each bond along the one-dimensional path through the system. Schmidt values $\lambda_j$ with $j>\chi$ are set to zero, effectively truncating the entanglement spectrum and thereby limiting how much entanglement $S_A$ can be represented. 
For neural quantum states, the natural question arises: what determines how much entanglement can be represented by a given architecture? 
In order to tackle this question, we have to be even more precise and distinguish: (i) capability -- what can the architecture represent if the best choice of parameters is found, which may provide a highly non-trivial task; (ii) trainability -- (how) can we determine these optimal parameters; and (iii) typicality -- how much entanglement\footnote{Or whatever other measure we want to apply to quantify expressivity.} does this architecture feature upon random initialization, i.e. without any training. 
We discuss some results on the capability and typicality of neural quantum states with regards to entanglement below, and refer to section \ref{sec:TrainAndDesign} for more details on trainability in general. 

\subsection{Capability}\label{sec:Capability}
A number of research papers following different strategies has by now found that there are (at least) two ingredients with a strong influence on the capabilities of a given architecture: 

\paragraph{Locality.--}
For restricted Boltzmann machines, the spatial range of the connections constrains the possible entanglement. If every hidden unit couples only to visible spins within a neighborhood of bounded spatial range, the represented states satisfy an area-law bound~\cite{Deng2017}. Sparsity alone is insufficient: hidden units connecting only two spins can still generate volume-law entanglement when an extensive number of such connections join widely separated spins across the bipartition.
Long-range connectivity therefore permits volume-law entanglement, although it does not guarantee that a particular state can be represented or optimized efficiently.

\paragraph{Non-linearity.--} 
\index{Non-linearity}
We have seen in Sec.~\ref{sec:Exact} at the example of the RBM how the hidden units effectively can mediate higher-order correlation function. Beyond the concrete examples shown above, one can also see how (higher-order) correlations between the visible units mediated by the hidden units emerge through a Taylor expansion, see \cite{Mehta2019} for more details.

Under suitable analyticity and boundedness assumptions, Ref.~\cite{Paul2026} bounds the entanglement entropy of feed-forward NQS with \(K\) scalar nonlinearities by \(S_A=O(K\log N)\). Consequently, a fixed number of nonlinearities cannot support volume-law entanglement as the system size grows.
The results of \cite{Paul2026} are in line with earlier work emphasizing the role of the depth \cite{Gao2017}. 
In Ref.~\cite{doeschl2025}, the standard non-linear activation function is fully replaced by an expansion in orders of products of the visible units or correlations. This correlator Transformer approach provides a particularly clear picture on the role of the non-linearity: it is shown in \cite{doeschl2025} that in order to represent volume law entanglement, correlations of the order of the system size are required. Typical non-linear activation functions however have very quickly decaying pre-factors of such high-order correlations of the visible units. The required large pre-factors can be restored through deeper networks, where the repeated application of the corresponding non-linearity enables higher-order correlation between the visible units. 

\index{Determinant}
As pointed out in \cite{doeschl2025} and \cite{Paul2026}, the determinant (and similarly the Pfaffian) in the fermionic ans\"atze described above can effectively be viewed as a special non-linear activation function, which immediately enables access to high order polynomials of the inputs. 
These determinant and Pfaffian based constructions therefore more naturally represent states featuring high amounts of entanglement. 
While this can be naturally seen through the arguments given in \cite{doeschl2025} in terms of high order polynomials of the inputs which encode the entanglement, one can also see this from a more physical point of view, as it has been shown that states with a Fermi surface naturally exhibit an entanglement scaling of $L^{d-1}\log L$, so a multiplicative logarithmic correction to an area law scaling \cite{Swingle2010}. The determinant construction naturally encompasses states featuring a Fermi surface and thus the corresponding entanglement scaling.

This favorable behavior of the determinant has also been observed in practice: Ref.~\cite{Passetti2023} found that representing the ground state of the SYK model, which features volume law entanglement, requires an exponential in system size number of parameters if the state is represented by a feedforward neural network. At the time, the authors concluded that neural quantum states cannot represent volume law entangled states. A comment on this paper, Ref.~\cite{Denis2025}, argued that the failure to efficiently represent the state is due to the attempt to represent a fermionic ground state with an architecture that is not tailored towards fermions. 
A complementary perspective is provided by the role of the non-linearity: determinant-based ans\"atze provide high-order polynomial structure from the start, and therefore offer a much more suitable inductive bias for fermionic states with large entanglement than generic feed-forward architectures.

\subsection{Typicality}
In order to determine how much entanglement a given architecture typically features, the network parameters are randomly initialized, and the entanglement entropy is evaluated without any training. 
\index{Restricted Boltzmann machines}
Ref.~\cite{Deng2017} demonstrates that the von Neumann entanglement entropy for randomly initialized RBMs exhibits volume law behavior for the small system sizes considered, as long as the ratio of hidden to visible units does not become too large. Many hidden units, and therefore many variational parameters, may seem favorable for the expressivity of the ansatz. However, at least in the case of random initialization considered here, more hidden units lead effectively to a state closer to a product state because there is less dependence on the visible units \cite{Deng2017}. 

In \cite{Jreissaty2026}, different autoregressive architectures, which commonly feature a softmax as their output activation function, are considered. Autoregressive architectures are designed using a chain rule of probabilities, such that each local probability can be normalized, yielding a fully normalized probability, see Sec.~\ref{sec:Autoregressive}. The normalized probabilities enable perfect sampling and avoids Markov-chain Monte Carlo sampling. The output activation function is therefore commonly chosen to be a softmax. 
The authors of Ref.~\cite{Jreissaty2026} evaluate the second R\'enyi entropy $S_{2,A}$ for different widths of the distribution from which the random network parameters are sampled and examine the scaling of $S_{2,A}$ with the size of the region $A$. The two main findings of this work are: 
(i) the non-linear (output) activation function matters: 
the standard softmax normalization can suppress fluctuations and entanglement in randomly initialized autoregressive wavefunctions,
especially when the logits become large. They proposed a square-modulus normalization as an alternative output map, which restores stronger fluctuations and larger entanglement in the random-state ensemble; 
and (ii) the width of the random initialization distribution can strongly
affect both the entanglement of autoregressive NQS and their subsequent VMC performance.
For Gaussian-initialized RNN and autoregressive transformer wavefunctions, the average entanglement is typically maximized at an intermediate width: too small widths give nearly product states, while too large widths can lead, in softmax-based architectures, to localized output distributions and suppressed entanglement. The Gaussian width that minimizes VMC convergence time is also found at intermediate values and shifts to smaller values as the
network size increases. This suggests that initialization should be chosen with the entanglement structure of the ansatz in mind. 



\section{Trainability and design choices}\label{sec:TrainAndDesign}
The fact that a given network architecture has the capability to represent a certain class of quantum states, such as volume law entangled states, does not necessarily imply the conclusion that a specific or even any volume law entangled state can be found upon training the neural quantum state. 
For example, restricted Boltzmann machines can approximate arbitrary probability distributions over discrete variables~\cite{LeRoux2008}.
This establishes universality for the Born probabilities and, through their square roots, for the wavefunction moduli \footnote{A general quantum state additionally requires a representation of its signs or phases.}. 
Universality however does not guarantee a polynomial number of
parameters or a well-conditioned optimization problem.
For example, exact zeros in a standard real-parameter RBM
require limiting parameter values. However, such an approximation might require the network weights to become extremely large, which can be very hard to optimize to \cite{doeschl2025}. 

In general, beyond theoretical considerations as discussed above, these questions can be extremely hard to separate: if we perform variational Monte Carlo for example to find the ground state of a system and do not converge to the true ground state, is the reason the limited capability of the ansatz, or the challenging optimization landscape which keeps us from finding the network parameters encoding the desired quantum state? 
Below we discuss some design choices as well as possible routes towards convergence.

\paragraph{Reference basis.--} 
First, one must choose a reference basis. Since the network represents amplitudes
$\psi_\theta(\mathbf{s})$ in this basis, the complexity of the amplitudes and phases, as well as the optimization problem, can depend
strongly on the basis choice. 
A basis close to an approximate eigenbasis can make the wavefunction compact, with most weight concentrated on a reference configuration and physically interpretable excitations \cite{Sobral2025}. This compactness, however, is not automatically advantageous for a generic NQS. A very peaked distribution can make sampling difficult, since rare configurations may still contribute substantially to the local energy or gradient. 
This sampling issue is closely related to the support-mismatch problem discussed in Ref.~\cite{Wan2026BlurredSampling}: even if a wavefunction is compact in a given basis, standard VMC estimators can become unstable or biased when the sampling distribution fails to cover configurations that are needed to evaluate local energies, gradients, or time-evolution
updates.
A peaked distribution can also make optimization difficult: representing near-zero amplitudes over a large part of Hilbert space often requires large logits, weights, or biases, which may be hard to reach in practice and can lead to ill-conditioned updates. A flatter basis distribution can therefore be preferable, even if it is less compact, because the required correlations can be encoded with lower-order terms and more moderate parameter values. This viewpoint is consistent with analyses of NQS basis dependence in terms of correlator, cluster, or cumulant expansions, where the relevant question is not only how localized the probability distribution is, but how simple the amplitude and phase structure are in the chosen basis \cite{doeschl2025,CortesSantamaria2026}.

A further complication is that basis choice can affect trainability even when the target state remains representable. Kožić et al. showed in a rotated Ising model that local basis rotations can relocate the exact wavefunction within the variational loss landscape, increasing its geometric distance from typical initializations and making optimization more likely to become trapped in saddle-point or high-curvature regions. Thus, basis dependence is not only a question of expressivity or sampling, but also of the geometry of the optimization landscape \cite{Kozic2026}. The best basis is therefore not universally the most localized or the flattest one, but the one in which the target state is simple for the chosen architecture, sampling strategy, and optimizer.

\paragraph{Reference sign or phase structure.--}
Second, one may build in a reference sign or phase structure. 
For real wavefunctions it is often useful to separate amplitudes and signs,
\begin{equation}
    \psi(\mathbf{s})
    =
    |\psi(\mathbf{s})|\,S(\mathbf{s}),
    \qquad
    S(\mathbf{s})\in\{-1,+1\}.
\end{equation}
More generally, for complex wavefunctions one may separate amplitude and phase. The sign or phase structure can be the most difficult part of the wavefunction to learn. Supervised studies of frustrated magnets found that learning the signs generalizes much worse than learning the amplitudes \cite{Westerhout2020GeneralizationSigns}, and variational studies
of the frustrated $J_1$--$J_2$ model showed that optimization can get stuck in low-energy states with an incorrect or overly simple sign structure \cite{Bukov2021RuggedLandscape,SzaboCastelnovo2020SignProblem}. A common strategy is therefore to build in part of the sign structure explicitly. For bipartite antiferromagnets, the Marshall sign rule provides such a reference sign, and it has often been used either as an explicit gauge transformation or as a prior to stabilize NQS optimizations \cite{Marshall1955Antiferromagnetism,Rende2024}. This strategy is powerful when the reference sign is accurate, but it can also bias the optimization if the true ground-state sign structure deviates from it.

For doped or fermionic lattice models, the sign structure becomes even more subtle. In Fock space, the basis states already contain the fermionic operator ordering. The neural network represents the coefficients in this fixed Fock basis. Thus, in a second-quantized formulation, a determinant-based ansatz should not be described as ``enforcing antisymmetry'' of the coefficient function under particle exchange. Rather, the determinant provides a structured sign and nodal pattern for the Fock-space amplitudes, inherited from the underlying single-particle orbitals or from their configuration-dependent generalizations. This can be a useful physical prior for fermionic systems, as seen in determinant-based NQS for the $t$--$J$ model \cite{LangeBoehler2025}. At the same time, studies of autoregressive RNNs for doped antiferromagnets show that the difficulty is not only the fermionic sign: doping also enlarges the Hilbert space and can make both amplitude and phase distributions substantially more complex \cite{Lange2024TJDispersions}. More recently, Boolean Fourier analysis has provided another perspective on sign structures by expanding $S(\mathbf{s})$ in parity functions,
\begin{equation}
    S(\mathbf{s})
    =
    \sum_{I\subseteq \{1,\dots,N\}}
    a_I
    \prod_{i\in I} s_i .
\end{equation}
In this language, sign learning is related to identifying the relevant high-order parity features. This suggests that difficult sign structures may not be structureless, but may require architectures or input features adapted to the appropriate correlators
\cite{Schurov2025BooleanFourierSigns}.

\paragraph{Symmetries.--}
Third, symmetries can be imposed either by the architecture or by explicit projection. Enforcing particle-number conservation, spin symmetries, translation invariance, point-group symmetries, or gauge constraints reduces the effective variational space and can improve both expressivity and trainability. 

Fixed magnetization or particle number can be enforced in Markov-chain sampling by initializing in the desired sector and using conserving proposals, such as spin/site exchanges or particle moves. Autoregressive models can enforce the same constraints by restricting their conditional probabilities to choices compatible with the target sector \cite{HibatAllah2020RNN,Morawetz2021U1RNN,Malyshev2023QuantumNumberSymmetries}.

One possibility to explicitely employ also e.g. lattice symmetries is explicit symmetry projection. Start from an unconstrained variational state $|\phi_\theta\rangle$, which need not be a symmetry eigenstate. We seek a state satisfying $\hat U_g|\psi_{\theta,\chi}\rangle =\chi(g)|\psi_{\theta,\chi}\rangle$. For a finite symmetry group and a one-dimensional unitary representation $\chi$, define
\begin{equation}
  |\psi_{\theta,\chi}\rangle
  =\hat P_\chi|\phi_\theta\rangle,
  \qquad
  \hat P_\chi
  =\frac{1}{|G|}\sum_{g\in G}\chi(g)^*\hat U_g.
\end{equation}
Reindexing the sum with $g'=hg$ gives
\begin{equation}
  \hat U_h\hat P_\chi
  =\frac{1}{|G|}\sum_{g'\in G}
       \chi(h^{-1}g')^*\hat U_{g'}
  =\chi(h)\hat P_\chi.
\end{equation}
The projected state therefore has the desired symmetry, provided it is nonzero. This is the same construction used to form symmetry-adapted basis states in exact diagonalization.
If the symmetry acts on basis configurations as
\(\hat U_g|s\rangle=|gs\rangle\), the projected coefficients are
\begin{equation}
    \psi_{\theta,(\chi)}(\mathbf{s})
    = \frac{1}{|G|}
    \sum_{g\in G}
    \chi(g)^*
    \phi_\theta(g^{-1}\mathbf{s}).
\end{equation}
Here $g^{-1}\mathbf{s}$ denotes the configuration obtained by applying the inverse symmetry operation. The character $\chi(g)$ determines how the wavefunction transforms under the symmetry.
For fermions, the action on a canonically ordered Fock basis can additionally contain a reordering sign:
\begin{equation}
    \hat U_g|s\rangle=\eta_g(s)|gs\rangle.
\end{equation}
The coefficient representation of the projection then becomes
\begin{equation}
    \psi_\theta^{(\chi)}(s)
    =\frac{1}{|G|}\sum_{g\in G}
      \chi(g)^*\,\eta_g(g^{-1}s)\,
      \psi_\theta(g^{-1}s).
\end{equation}
These basis-dependent signs must be included when projecting fermionic states onto spatial symmetry sectors.

For translations acting without additional basis phases, let $(T\mathbf{s})_i=s_{i-1}$ on a periodic chain of $N$ sites. Choosing $\chi(T)=e^{ik}$, with $k=2\pi m/N$, gives
\begin{equation}
  \psi_{\theta,k}(\mathbf{s})
  =\frac{1}{N}\sum_{r=0}^{N-1}
       e^{-ikr}\phi_\theta(T^{-r}\mathbf{s}),
  \qquad
  \psi_{\theta,k}(T\mathbf{s})
  =e^{-ik}\psi_{\theta,k}(\mathbf{s}).
\end{equation}
For $k=0$, this reduces to averaging over translated configurations. For fermionic translations, the basis signs described above must also be included.

The practical disadvantage is that explicit projection requires evaluating the original ansatz on up to $|G|$ symmetry-related configurations. This can be particularly expensive for determinant- or Pfaffian-based fermionic states discussed in Sec.~\ref{sec:fermions}, where each symmetry image may require a separate determinant or Pfaffian evaluation.

An alternative is to build the symmetry directly into the architecture. As discussed for CNNs in Sec.~\ref{sec:CNN}, convolutional layers with shared weights are \emph{translation equivariant}: translating the input configuration translates the resulting feature maps,
\begin{equation}
    h_i(T\mathbf{s})=h_{i-1}(\mathbf{s}).
\end{equation}
To obtain a translation-invariant wavefunction in the $k=0$ sector, one can apply a global pooling operation,
\begin{equation}
    H_0(\mathbf{s})=\sum_i h_i(\mathbf{s}),
    \qquad
    H_0(T\mathbf{s})=H_0(\mathbf{s}),
\end{equation}
followed by an appropriate scalar output function, for example $\psi_\theta(\mathbf{s})
=\exp[f_\theta(H_0(\mathbf{s}))]$.

More generally, a Fourier-transformed readout can be used to construct wavefunctions with a prescribed crystal momentum, as implemented in symmetry-equivariant neural quantum states
\cite{RothMacDonald2021GCNN,RothSzaboMacDonald2023}:
\begin{equation}
    H_k(\mathbf{s})
    =\sum_i e^{-iki}h_i(\mathbf{s})
\end{equation}
transforms as
\begin{equation}
    H_k(T\mathbf{s})
    =e^{-ik}H_k(\mathbf{s}).
\end{equation}
Such a readout can therefore directly represent a wavefunction in the momentum-$k$ sector, for example $\psi_\theta(\mathbf{s})=H_k(\mathbf{s})$, or $H_k(\mathbf{s})$ multiplied by a translation-invariant function. Importantly, applying a generic nonlinear function such as an exponential to $H_k$ would not preserve its transformation law for nonzero momentum.

The same principle extends beyond translations: group convolutional neural networks construct feature maps equivariant under larger lattice symmetry groups, including rotations and reflections, and combine them with symmetry-adapted readouts \cite{RothMacDonald2021GCNN}.
Built-in equivariance can avoid separate evaluations of all symmetry-related inputs, but group-indexed feature maps and group convolutions also carry computational overhead. GCNNs are therefore a useful symmetry-adapted architectural choice, rather than a universally preferred NQS construction.

In practice, the best-performing NQS are often not generic neural networks, but architectures in which physical structure is built in from the start.

\paragraph{Initialization.--}
In order to ease the optimization problem, one can initialize the network parameters in a favorable place in the optimization landscape. This can be done by setting the network weights according to the entries of a matrix product state \cite{Kaneko2025}, which can be efficiently optimized within the capacities of MPS using the DMRG. While this is in general an intriguing option, it can in practice limit the architectural choices of the neural quantum state. 
Another option is to first perform a state reconstruction task by using data from a quantum simulator. If the available data are projective measurements in one basis, that basis can be chosen as the reference basis of the NQS and the Kullback-Leibler divergence or Wasserstein metric can be minimized to match the probability distribution given by the NQS with the measured data distribution \cite{Czischek2022,Moss2024,Lange2025_hybrid}. Going beyond snapshots in one basis is possible by either considering a few local rotations, which can still be computed \cite{Bennewitz2022}, or by additionally performing a minimization to match global correlations in one or more bases beyond the reference basis \cite{Lange2025_hybrid}. These works have demonstrated that improved convergence of the subsequent ground state search can be achieved if the NQS is initialized using data from a state that is close to the ground state. This advantage remains when using experimental data, where state preparation and measurement imperfections can yield a data set significantly different from the ideal ground state. 
In the absence of numerical or experimental data, one can also choose the random distribution and its width in a favorable manner as discussed in Sec.~\ref{sec:Entanglement}, see also e.g. Ref.~\cite{Jreissaty2026}. 

\paragraph{Quantum geometric tensor.--}
\index{Quantum geometric tensor}
One perspective on the complexity of the optimization landscape is provided by the quantum geometric tensor of the variational manifold (the $S$-matrix) introduced in the context of stochastic reconfiguration above. 
Its spectrum gives local information about which parameter directions correspond to physically distinct changes of the quantum state. Large eigenvalues correspond to directions in which the state changes strongly, while small eigenvalues correspond to flat, redundant, or poorly sampled directions. 
In the SR update, Eq.~\ref{eq:SR}, the energy gradient is preconditioned with the inverse of $S$, so directions in which a small parameter change produces a large change of the quantum state are correspondingly rescaled.

The rank of the geometric matrix counts locally independent,
physically distinct tangent directions.
For real variational parameters, this is the real rank of the
metric \(g=\operatorname{Re}S\); for a holomorphic complex
parametrization, the complex rank of \(S\) counts complex tangent
directions.
An effective rank obtained by discarding small eigenvalues
additionally depends on the threshold, parameter scaling, and
sampling noise.
In particular, the rank of a sampled covariance is limited by
the sample count. 
Rank saturation under widening is therefore
informative only after this statistical ceiling has been
excluded.
Note however that the relevant geometry of the variational manifold evolves during training:
The spectrum of the QGT can also change substantially during training and across physical regimes, as observed for complex RBM wavefunctions in Ref.~\cite{Park2020} and for vision Transformers and hidden fermion determinant states in \cite{Conoscenti2026}.
The rank of the quantum geometric tensor should not be interpreted as a global measure of the expressivity of the ansatz. Rather, it measures the dimension of the local tangent space of physically distinct wavefunction variations at the current parameter point. Since this tangent space changes during training, the QGT rank is a local and trajectory-dependent diagnostic. It is nevertheless useful in practice:
if increasing the number of parameters no longer increases the effective QGT rank near the optimized state, and the variational accuracy saturates at the same time, then the additional parameters are largely redundant for the state being represented \cite{Dash2025}. Conversely, a growing QGT rank indicates that the enlarged ansatz provides additional independent directions in Hilbert space that the optimizer can use. In Ref.~\cite{Dash2025}, the width of the network is increased at fixed depth to increase the number of parameters. 
From the QGT point of view, increasing width and increasing depth explore different extensions of the variational manifold. Width adds more tangent vectors of the same structural form, whereas depth changes the non-linear map itself, as discussed in Sec.~\ref{sec:Capability}, and can therefore modify the tangent space qualitatively. A saturation of the QGT rank under widening indicates local redundancy within that family, but it does not rule out an increase of the effective rank, or an improvement in accuracy, under a change of architecture such as adding depth.

The geometric matrix $S$ describes the geometry of the variational manifold, but does not by itself determine the update.
The force
\begin{equation}
    F_k
    =\langle D_k|(\hat H-E_\theta)|\bar\psi_\theta\rangle
\end{equation}
measures the overlap of a physical tangent vector with the energy
residual. The imaginary-time direction is the negative of this
residual.
For real parameters, the SR equation reads
\begin{equation}
    \operatorname{Re}S\,\delta\theta
    =-\delta\tau\,\operatorname{Re}F,
\end{equation}
whereas for holomorphic complex parameters it is
\begin{equation}
    S\,\delta\theta=-\delta\tau\,F.
\end{equation}
Both equations select the tangent-space change that best
approximates an imaginary-time step, with the appropriate real
or complex parameter variations.

Thus $F$ tells us which directions in the
tangent space are energetically useful, while $S$ tells us how these tangent vectors overlap with one another. The SR equation
therefore finds the linear combination of tangent vectors that best approximates the imaginary-time update within the variational manifold. Convergence depends not only on the rank of $S$, but also on whether the force vector has support in well-conditioned directions of $S$. If $F$ points mostly into small-eigenvalue or noisy directions, the SR update becomes unstable and regularization is required.

In combination with the variational error and the stochastic-reconfiguration force vector, the QGT spectrum provides a useful diagnostic of whether convergence is limited by insufficient local expressivity, ill-conditioning, or by the global optimization landscape
\cite{Park2020,Dash2025}.

\paragraph{Concluding remarks.--} 
Neural quantum states provide a flexible variational ansatz for strongly correlated quantum systems. Their appeal lies in the possibility of combining neural-network expressivity with physical structure, such as locality, symmetries, reference signs, Jastrow factors, determinants, Pfaffians, or autoregressive factorizations. At the same time, expressivity alone is not sufficient: an architecture may be capable of representing a target state, but the corresponding parameters may still be difficult to find in practice. 
More broadly, understanding how expressive different NQS architectures really are, if and when they work well in practice, and why particular design choices succeed or fail remains an active area of research. These notes aim to provide some intuition for these questions by separating capability, typicality, and trainability, and by illustrating how architectural ingredients such as nonlinearities, connectivity, symmetries, basis choice, and fermionic determinant structures affect the states that can be represented and optimized. The usefulness of an NQS therefore depends on the interplay between capability, typicality, trainability, sampling, and the chosen reference basis. This is both a challenge and an opportunity. Rather than searching for a universally optimal neural network ansatz, current progress suggests that the most successful approaches are those in which machine-learning flexibility is combined with problem-specific physical insight. Neural quantum states should therefore be viewed not as a replacement for traditional variational ans\"atze,but as a framework that can extend them in a highly expressive form.

\section{Acknowledgments}
I am grateful to the many people from whom I learned and with whom I discussed all neural quantum state related aspects. I want to in particular thank (in alphabetical order) Julian Blasek, Annika B\"ohler, Francesco Conoscenti, Fabian D\"oschl, Hannah Lange, Roger Melko, and Anka van de Walle, with whom I gained a deeper understanding of many of the things presented in these notes. 
I gratefully acknowledge funding by the Deutsche Forschungsgemeinschaft (DFG, German Research Foundation) through FOR5919 – Grant No. 550495627 and under Germany’s Excellence Strategy—EXC-2111—390814868, by the European Research Council (ERC) under the European Union's Horizon Europe research and innovation programme, ERC Starting Grant QuaQuaMA (Grant No. 101217531), and by LMUexcellent, funded by the Federal Ministry of Education and Research (BMBF) and the Free State of Bavaria under the Excellence Strategy of the Federal Government and the L\"ander.

\clearpage
\bibliographystyle{unsrt}
\bibliography{library}

\end{document}